\documentclass{article}

\usepackage{arxiv}
\usepackage[american]{babel}
\usepackage[utf8]{inputenc} 
\usepackage[T1]{fontenc}    
\usepackage{hyperref}       
\usepackage{url}            
\usepackage{booktabs}       
\usepackage{amsfonts}       
\usepackage{nicefrac}       
\usepackage{microtype}      

\usepackage{graphicx}
\usepackage{doi}
\usepackage{tabularx}

\usepackage{subcaption}
\usepackage{amsmath}
\usepackage{mdframed}
\usepackage{longtable}
\newcolumntype{P}[1]{>{\raggedright\arraybackslash}p{#1}}
\usepackage{comment}
\usepackage{csquotes}
\usepackage[style=apa,backend=biber]{biblatex}
\AtBeginBibliography{\raggedright}
\usepackage[table]{xcolor}
\usepackage{multirow}

\usepackage{array}
\title{Recalibrating the Reserve Bank of New Zealand's {Medium-Term} Official Cash Rate Projections\thanks{\textbf{Acknowledgments.} This research received no specific funding.}}

\author{ 
\href{https://orcid.org/0000-0001-9416-1435}{\includegraphics[scale=0.06]{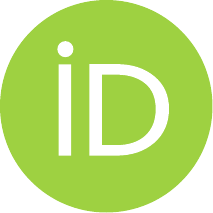}\hspace{1mm}Teo ~Susnjak} \thanks{Corresponding author: t.susnjak@massey.ac.nz.} \\
    School of Mathematical and Computational Sciences\\
    Massey University, Albany, New Zealand\\[0.4em]
    Department of Computer Science\\
    Aalborg University, Aalborg, Denmark\\
}

\date{}
\renewcommand{\headeright}{}
\renewcommand{\undertitle}{A Preprint}
\renewcommand{\shorttitle}{Recalibrating Policy-Rate Forecasts}

\usepackage{placeins}\usepackage{float}
\hypersetup{hidelinks}
\begin{document}
\raggedbottom
\maketitle

\section*{Highlights}
\begin{itemize}
    \item We used past forecast errors and the Reserve Bank of New Zealand's economic outlook to adjust medium-term forecasts of the interest rate it sets. Nine to fifteen months ahead, the adjustment cut mean absolute error by 40\% and improved 43 of the 54 historical forecasts (80\%).
    \item Adding the banks' inflation, output-gap and unemployment forecasts to the rate-only correction increased mean absolute error in all three countries at nine to fifteen months.
    \item A simpler correction used only the current rate, the bank's projected rate and the forecast horizon. It had the lowest mean absolute error on those forecasts, 0.56 percentage points compared with 0.99 for the bank.
    \item For external validation in Sweden and Norway, the central banks' published forecasts were more accurate on average than all three corrections we fitted to each country's data at the same horizons.
\end{itemize}


\begin{abstract}
Does a central bank's economic outlook help readers forecast policy rates more accurately than its published path alone? We evaluated 54 forecasts from 19 Reserve Bank of New Zealand releases between 2019 and 2025. At each release, we used past forecasts with known outcomes to adjust the Bank's projection of the quarterly-average Official Cash Rate nine to fifteen months ahead. A correction that translated the Bank's outlook into a rate signal using a mandate-specific Taylor rule reduced mean absolute error from 99.1 basis points for the published path to 59.5. A rate-only benchmark, specified after model selection, used current and projected rates and the forecast horizon. Its mean absolute error was 55.6 basis points, though the paired comparison left its advantage over the Taylor-based correction uncertain. With three-release blocks, the selection-adjusted 95\% lower bound on the Taylor-based gain over the published path fell below zero. In the full Swedish and Norwegian samples, the central banks' published paths outperformed all three locally fitted corrections. Adding inflation, output-gap and unemployment forecasts to the rate-only model increased mean absolute error in all three countries. In New Zealand, past errors and rates available at release were enough to improve on the historical path.
\end{abstract}

\keywords{{central bank interest rate projections} \and Official Cash Rate \and {forecast evaluation} \and forecast recalibration \and real-time data \and Taylor rules}

\section{Introduction}\label{sec:introduction}

A central bank's past forecast errors and current economic outlook may provide a useful signal to readers deciding whether to adjust its latest policy-rate projection and by how much. For a borrower refinancing a year ahead, the level of the policy rate carries significance well beyond the next announcement. Research shows \parencite{Detmers2012Information} that before the global financial crisis, the rate projections published by the Reserve Bank of New Zealand (RBNZ) influenced market expectations of short-term rates up to a year ahead, while in Sweden and Norway, unexpected revisions to the rate paths published by the two central banks also moved longer-term market yields \parencite{brubakk2021}.
Thus, we compare the RBNZ's Official Cash Rate (OCR) path nine to fifteen months ahead with two recalibrated forecasts a reader could construct, one from the bank's economic outlook and one from its current and projected rates.

\begin{figure}[htbp]
\centering
        \includegraphics[width=0.88\linewidth]{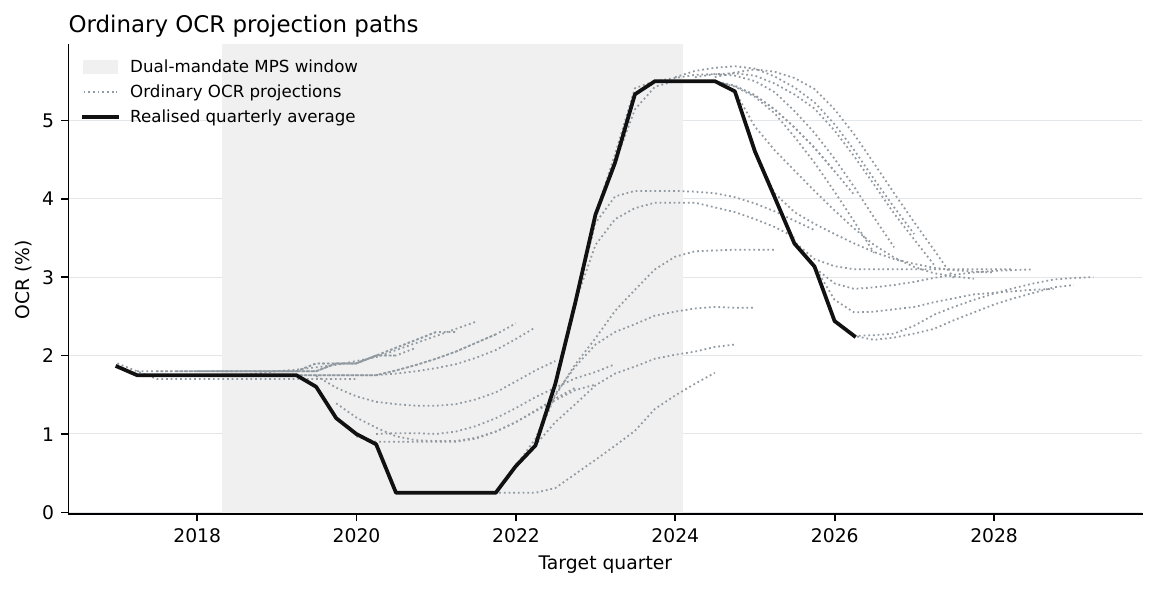}
        \caption{Realised OCR (daily weighted quarterly average) and the RBNZ's projected OCR paths from 34 Monetary Policy Statements beginning in November 2016. The sample excludes earlier rate proxies, two paths of uncertain comparability at the effective lower bound, and two unconstrained paths. Some projections extend beyond the final observed quarter. Shading marks the dual mandate for price stability and maximum sustainable employment. May 2018 was the first statement under the dual mandate and February 2024 the first after the employment objective ended in December 2023.}
    \label{fig:ocr}
\end{figure}

New Zealand offers a history of numerical rate guidance extending back to the late 1990s \parencite{RudebuschWilliams2008}. The RBNZ introduced the OCR in 1999 \parencite[41]{RBNZ2003MPS}. At the time, the published path referred to the 90-day bank bill rate. {The RBNZ described the path as a guide to how it might respond to new information, {explaining in 2016,}} \enquote{It is not a commitment from the Bank to a specific set of actions} {\parencite[4]{McDermott2016}}. {The path therefore describes how the Bank expected to set rates given its economic outlook at the time.} In 2016 the RBNZ began publishing a path for the OCR itself \parencite{Hawkesby2019Communications}. Figure~\ref{fig:ocr} shows where these historic projected paths diverged from the realised OCR.

Earlier work \parencite{Goodhart2011Interest} assessed the accuracy of the RBNZ's 90-day bank bill rate projections. For New Zealand, Sweden and Norway, \textcite{bjornland2020} found that international indicators such as US economic activity, oil prices and foreign inflation helped anticipate revisions to the published rate paths. Here we examined the information contained in the Bank's own release, using the Taylor rule \parencite{Taylor1993} to translate its forecasts of inflation and activity into a policy-rate signal, alongside an employment term during New Zealand's dual mandate, while using earlier completed forecasts to estimate how much to adjust the published path. 
Across 54 New Zealand forecasts from 19 releases between 2019 and 2025, the economic outlook-based correction reduced mean absolute error from 99.1 to 59.5 basis points. The simpler rate-only correction was more accurate on average, achieving a mean absolute error of 55.6 basis points. In order to test the portability of the models to other contexts, we considered 
Swedish and Norwegian central banks, which also publish their projected policy rates alongside the economic outlook. To compare the three banks on equal methodological terms, we used the same inflation-and-output-gap-only Taylor rule in all three countries and fitted each correction to each bank's past forecasts. On these tests, the calibrated correction improved on the published path in New Zealand and increased mean absolute error in Nordic countries.

\section{Related Work}\label{sec:related_work}

\subsection{Forward Guidance, Transparency, and the Expectations Channel}

Publishing a rate path can bring market expectations closer to the bank's intended policy when market participants have incomplete information about its decisions \parencite{RudebuschWilliams2008}. Historic RBNZ guidance has influenced market prices \parencite{MoessnerNelson2008}, as did unexpected changes in the Swedish and Norwegian paths \parencite{brubakk2021}. In Norway and Sweden, \textcite{natvik2020} found that when the central bank surprised investors with its rate decision, investors revised their forecasts of future short-term rates. These revisions brought forecasts closer, on average, to the rates that followed. When investors revised their forecasts in response to what the bank said about future rates, their forecasts became no more accurate on average.

That lack of accuracy gain raises a basic question about how to interpret
deviations from a published path. \textcite{CampbellEvansFisherJustiniano2012}
distinguish guidance that forecasts likely policy (Delphic) from guidance that
commits to it (Odyssean). In these scenarios, a missed commitment is a broken promise, whereas a
missed conditional projection is a forecast error that can be evaluated
empirically. Much of the forward-guidance literature studies commitment-based
promises of low rates
\parencite{Bilbiie2019,DelNegroGiannoniPatterson2023,McKayNakamuraSteinsson2016}.
The RBNZ, by contrast, describes its published path as conditional rather than
a commitment \parencite{McDermott2016}, so its misses are therefore forecast errors.
Because market participants interpret policy signals jointly with the economic
outlook they imply \parencite{AndradeGaballoMengusMojon2019}, and published
macroeconomic projections themselves carry information about future policy
rates when no rate path is published \parencite{Hubert2015ECB}, a central
bank's accompanying outlook is a natural candidate alongside the path itself
when testing whether published rate projections leave predictable errors.

\subsection[Forecast Efficiency, Evaluation, and Real-Time Vintage Data]{Forecast Efficiency, Evaluation, and Real-Time Vintage Data}
\label{sec:forecast-efficiency}

Under symmetric squared-error loss, an efficient forecast has an expected error of zero given the information available at release \parencite{Nordhaus1987}. Under inflation-forecast targeting, projected inflation also guides policy \parencite{Svensson1997}. Whether errors in the published rate path are predictable depends in part on how the bank weighs those errors. When overprediction and underprediction carry different costs, an optimal forecast can be systematically biased \parencite{PattonTimmermann2007Properties}. For longer-term rate projections, \textcite{Frenkel2022Testing} estimated that central banks treated overprediction as about twice as costly as underprediction of the same size. Uncertainty about how strongly policy affects the economy can also justify a smaller policy response \parencite{Brainard1967}. Even where predictable errors exist, however, correcting them out of sample can be difficult. In a forecast-combination setting under squared-error loss, \textcite{GibbsVasnev2024} show that estimation uncertainty in a fitted bias correction can inflate forecast-error variance and offset its benefit when the bias signal is weak relative to noise.

For New Zealand, historic RBNZ forecast audits compared the Bank's errors across horizons and assessed its accuracy against other forecasters \parencite{LabbePepper2009,Reid2016,BohmSing2022}. These comparisons have left open which errors a reader could have anticipated (and reduced) from the economic outlook published with the rate path. Relative predictive accuracy can be assessed on average \parencite{DieboldMariano1995} or conditional on the release-time information available at the forecast date \parencite{GiacominiWhite2006}. For either comparison, the relevant vintage is the one available at release \parencite{CroushoreStark2001}. For US output gaps, subsequent revisions were comparable in size to the original estimates \parencite{OrphanidesNorden2002} and altered the implied Taylor-rule
prescriptions \parencite{Orphanides2001}.

\subsection{Monetary Policy Rules, Rate Smoothing, and the Dual Mandate}

In the benchmark rule proposed by \textcite{Taylor1993}, policy interest rates
rise when inflation exceeds its target or output exceeds its sustainable level.
In a forward-looking version of this rule, the policy rate can
adjust gradually towards its target \parencite{ClaridaGaliGertler2000}, and such rate smoothing
shapes current financial conditions when households and markets expect rate
changes to persist \parencite{Woodford2001}. Within an inflation-forecast
targeting framework, \textcite{Svensson1997,Svensson1999} relates
today's rate setting to the expected return of inflation to target and the
accompanying path of output.

In practice, how a central bank weighs inflation against real activity depends
on its institutional mandate. In New Zealand, the objectives guiding that
judgement changed in 2018. The
\href{https://www.rbnz.govt.nz/-/media/project/sites/rbnz/files/monetary-policy/about-monetary-policy/policy-targets-agreements.pdf\#page=28}{March
Policy Targets Agreement} required the RBNZ to support maximum sustainable
employment alongside price stability, and the New Zealand Parliament enacted
the statutory dual mandate that December, with the new objective taking effect
in April 2019 \parencite{RBNZ2018PTA,NZLegislation2018MPA}. Under this
framework, unemployment mattered both as an indicator of inflationary pressure
and as evidence about employment in its own right. The agreement
specified an inflation target range and left the sustainable level of
employment to the RBNZ's judgement. That regime was later reversed when the New
Zealand Parliament restored price stability as the sole statutory objective of
monetary policy in December 2023 \parencite{NZLegislation2023EOA}.

Empirical studies have used Taylor-type rules both to check the internal
consistency of central-bank projections and to test whether macroeconomic rules
forecast realised policy rates. As a cross-check on the RBNZ's forecasting
model in New Zealand, \textcite{PlantierScrimgeour2002} proposed a Taylor rule
with a time-varying neutral real interest rate. Extending this
perspective across central banks, \textcite{hofmann2022} studied rate guidance
in New Zealand, Sweden, Norway and the United States, and their Taylor-rule
estimates for Norges Bank and the US Federal Reserve linked published rate
paths to each bank's forecasts of inflation and economic slack. Predicting the
policy rate subsequently realised, however, is a different test, and US
evidence on rule-based forecasting is mixed. In their post-1979 US sample,
\textcite{QinEnders2008} found that models using only past federal funds rates
forecast more accurately than the Taylor rules they tested. By contrast, when
modelling individual Federal Reserve rate decisions,
\textcite{KimJacksonSaba2009} found that a forward-looking Taylor rule produced
the most accurate out-of-sample forecasts among the models they compared.

\subsection{Evaluations of Published Rate Paths in Sweden and Norway}\label{sec:nordic-literature}

Norges Bank began publishing its policy-rate path in 2005 and the Riksbank in
2007. New Zealand had published a path for the 90-day bank bill rate since
1997 and switched to the OCR in November 2016 \parencite{hofmann2022}. In the first years of published Nordic rate paths,
\textcite[Tables~2--3]{kool2012utrecht} found that both banks achieved lower
mean absolute error (MAE) than a persistence forecast one to three quarters
ahead. Their benchmark held the average rate over the last five market
days of the preceding month fixed at every horizon. The authors described gains
over persistence as generally small and statistically significant only at short
horizons across the three banks they examined \parencite[footnote~11]{kool2015}. Over those early samples, \textcite{beechey2014}
likewise found similar precision for the central banks and market-implied
rates, with bias and inefficiency emerging at longer horizons. Subsequent
Swedish evidence showed a similar horizon pattern. \textcite{nordstrom2020} found
that the Riksbank achieved lower root mean squared error (RMSE) than a
persistence forecast at 3 and 12 months, whereas carrying forward the rate
observed on the forecast date was more accurate at two years. More recently,
the Riksbank's evaluation of its 2023--25 projections reported somewhat smaller
policy-rate forecast errors for its published path than for forecasts obtained
by applying revisions from its MAJA and Bayesian VAR models to its previous path \parencite{riksbank2026}.

Alongside overall accuracy, Nordic studies also document overprediction
in the periods they examined. During the low-rate years,
\textcite{alsterlind2017} found that the Riksbank and other forecasters tended
to project policy rates above subsequent outcomes. Across a sample covering
both Nordic banks, \textcite{Frenkel2022Testing} found the same upward tendency. At
the 5\% significance level, mean projections exceeded outcomes at
each quarterly horizon from 6 to 24 months in Sweden and from 15 to 24 months
in Norway.

\subsection[Research Gaps and Questions]{Research Gaps and Questions}
\label{sec:research-gaps}

Across these literatures, three questions remain for an outside reader
using published policy-rate paths to forecast realised rates. In the first instance, earlier
New Zealand studies evaluated projections for the 90-day bank bill rate.
How closely did the RBNZ's subsequent OCR projections track the realised
quarterly-average OCR as the forecast horizon lengthened? Next, although
Taylor rules have been used to check whether published rate paths are
internally consistent with a bank's own economic outlook, does that outlook
help a reader forecast the rate that follows? At nine to fifteen months (medium term), we
compare a correction using the outlook and a mandate-specific Taylor rule
with both the published path and a rate-only correction, using only
information available at each release. Lastly, how well does the same approach
work across different national banks? We test whether a correction based on a common Taylor
rule, fitted separately to each bank's past releases, improves on the
published paths in New Zealand, as well as Sweden and Norway at those same horizons.

\section{Methodology}

{{We first matched} each published path to the realised OCR {and assessed calibration} by horizon with Mincer--Zarnowitz regressions \parencite{MincerZarnowitz1969}, {{complementing} the RBNZ's broader forecast audits \parencite{Reid2016,BohmSing2022}. At each horizon {we regressed realised} rates on published projections. A calibrated path has an intercept of zero and a slope of one, so a one-percentage-point difference between projections corresponds, on average, to the same difference in outcomes.} {We then constructed} Taylor signals from the outlook available at each release {and used earlier} completed forecasts to estimate a correction to the medium-horizon path. The external {evaluation retained} the target and forecast horizons {and fitted a common} specification separately in each country.}

\subsection[Policy-rate releases and target quarters]{{Policy-rate releases and target quarters}}

\label{sec:data_construction}

\begin{figure}[htbp]
\centering
        \includegraphics[width=0.88\linewidth]{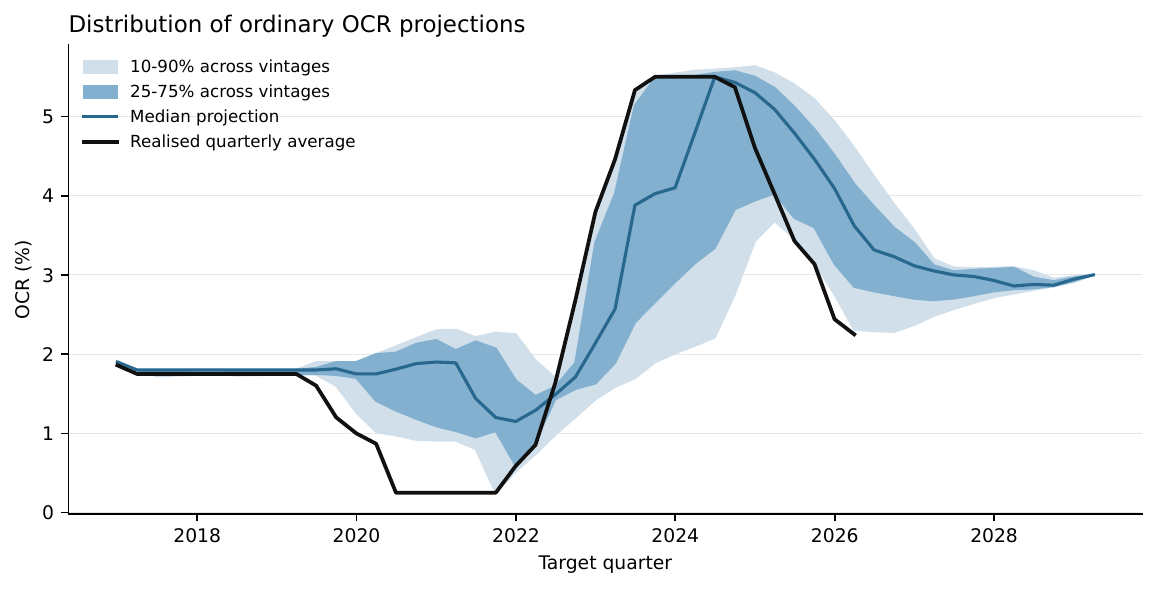}
        \caption{Distribution of {ordinary RBNZ OCR} projections across the same 34 vintages as Figure~\ref{fig:ocr}. The dark and light bands show the 25--75\% and 10--90\% cross-vintage ranges at each target quarter, the blue line is the median projection, and the black line is daily weighted quarterly-average realised OCR. These descriptive ranges mix forecast horizons and are not predictive intervals; the number of contributing vintages varies by target quarter.}
    \label{fig:ocr_fan}
\end{figure}

{Each quarterly RBNZ Monetary Policy Statement (MPS) provides a forecast vintage, the set of forecasts published together on that date \parencite{RichardsonWilliams2025}. {Each observation paired} a release with one target quarter. We matched the OCR projection with that release's forecasts for CPI inflation, the output gap and unemployment. At its 2022 peak, realised CPI inflation exceeded the 90th percentile of the projections published for that quarter (Supporting Figure~\ref{fig:appendix_macro_projection_inputs}). {The target was} the daily weighted quarterly-average OCR, the same quantity as the published projection (Figures~\ref{fig:ocr} and~\ref{fig:ocr_fan}).}

{Immediately after each MPS announcement, a reader knew the new OCR and had access to the economic outlook as originally published. To ensure that earlier forecast errors were observable by then, we ordered vintages by the first day of the release month,} $t_v$, {and trained the correction only on earlier forecasts whose target quarters had ended before that date.}

\begin{figure}[htbp]
\centering
        \includegraphics[width=0.8\linewidth]{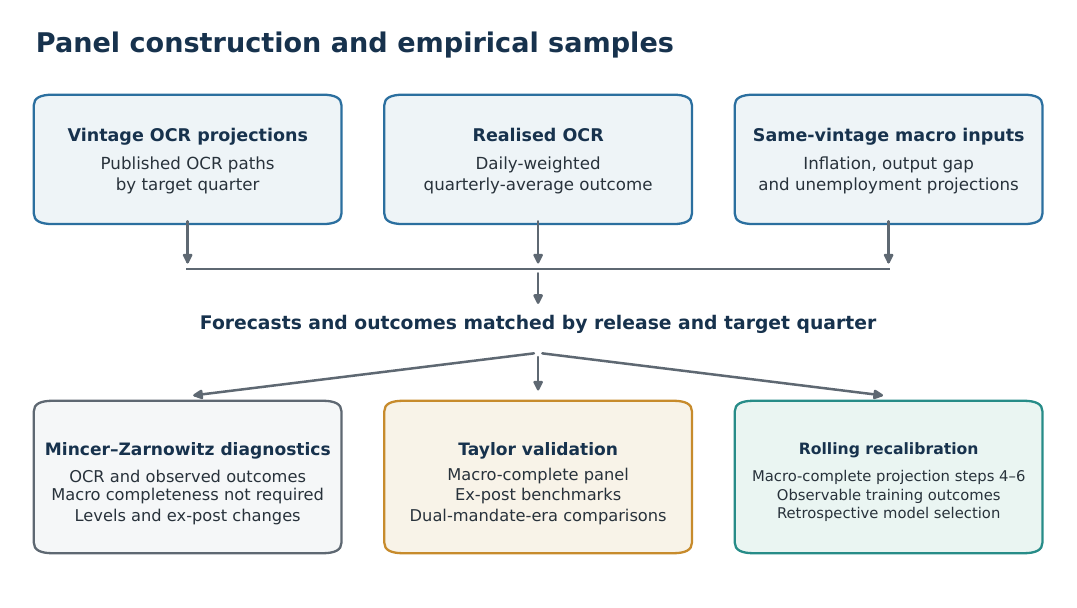}
        \caption{Panel construction and the three empirical samples. Vintage OCR projections and realised quarterly-average outcomes supplied the Mincer--Zarnowitz diagnostics without requiring complete macroeconomic inputs. The macro-complete panel supplied {ex post} Taylor-rule validation, including dual-mandate-era comparisons. Rolling recalibration used macro-complete observations at projection steps $h=4$--$6$ and admitted training outcomes only after they were observable.}
    \label{fig:method_vintage_horizon_observation}
\end{figure}

{We took each target quarter $\tau_{v,h}$ from the published path. Projection step $h=1$ denotes the release quarter, so $h=4$ means three quarters ahead, or about nine months. We defined the short, medium and long groups to comprise steps $1$--$3$, $4$--$6$ and $7$--$13$, respectively. The origin rate $i_{v,0}$ {denotes the rate announced at release. We used it as} the starting value for persistence and smoothing.}
{Figure~\ref{fig:method_vintage_horizon_observation} shows how the release--quarter {matches supplied} the three empirical samples.}

{The forecast {target determined which releases entered} the panel. Earlier projections referred to the 90-day bank bill rate or another short-term market rate \parencite{MoessnerNelson2008,Detmers2012Information,Frenkel2022Testing}{. Including them would have introduced} variation in the bill--OCR spread into the measured errors. Of the 38 releases from November 2016 through February 2026, 34 supplied ordinary OCR paths. In May and August 2020 we could not identify the OCR-labelled series as an ordinary policy path. The November 2020 and February 2021 series were explicitly unconstrained (Table~\ref{tab:release_inventory}).}
{Within those 34 releases, the level {regressions used} every published projection with a realised outcome. The Taylor-rule comparisons {also required} forecasts of inflation, the output gap and unemployment from the same release. The medium-horizon correction {further required enough completed observations to fit the model at each release}. {We left unavailable source inputs missing}. Several early releases lacked unemployment forecasts. Of the 34 releases, 30 provided usable Taylor inputs and 19 contributed scored medium-horizon forecasts (Supporting Figure~\ref{fig:taylor_panel_input_presence}).}

\subsection{Forecast design}

We used the published OCR path as the forecast anchor. The RBNZ's forecasts of inflation and the output gap also implied a rate under a Taylor rule. An unemployment term represented the dual mandate, and recursive smoothing allowed the implied rate to adjust gradually. We used these rules in two ways. For a historical benchmark, we estimated how closely a rule could track realised rates over the evaluation sample. For the forecast experiment, we estimated its parameters from earlier observable outcomes and used the implied rate as an input to the correction. Table~\ref{tab:design_taxonomy} distinguishes the two exercises. {The historical dual-mandate {comparison covered} May 2018 to December 2023. We compared rules tuned separately at each horizon with rules fitted once across either the three medium horizons or the three short horizons. We applied both sets of pooled weights to the medium horizons (Appendix~\ref{sec:appendix_taylor_details}).}

\begin{table}[!htbp]
\fontsize{9pt}{10pt}\selectfont
\centering
\caption{Historical rule benchmarks and rolling forecasts.}
\label{tab:design_taxonomy}
\begin{tabular}{lll}
\toprule
Design element & Role in study & Interpretation \\
\midrule
Horizon-specific Taylor tuning & Diagnostic benchmark & {Ex post} best fit at each horizon \\
Short-calibrated Taylor transfer & Rule-based benchmark & Short-horizon weights at later steps \\
Expanding-window corrections & Main recalibration experiment & Rolling-origin predictions \\
\bottomrule
\end{tabular}
\begin{minipage}{0.96\textwidth}
\footnotesize The pooled correction required 12 completed medium-horizon cases. Tuning its Taylor inputs required 18 eligible short-horizon observations. In New Zealand, training targets had to end before the release month, with outcomes through March 2026. In Sweden and Norway they had to end before the publication date, with outcomes through September 2026.
\end{minipage}
\end{table}

\subsection[Real-time Taylor signals under changing mandates]{{Real-time Taylor signals under changing mandates}}

\label{sec:realtime_regime_taylor_ml}

We calibrated the forecast signals using the economic outlook and completed outcomes available at each release.

{At each release, we used an expanding window of completed short-horizon forecasts to calibrate the Taylor rules.} {Short-horizon outcomes become available for calibration sooner than medium-horizon outcomes.} For rule family $f$ (single or dual mandate), we used earlier releases from that family with observed outcomes at steps 1--3. Let $f_j$ denote the mandate family of release $j$.
\begin{equation}
\mathcal C_{v,f}=\{(j,h): f_j=f,\ h\in\{1,2,3\},\ t_j<t_v,\ \tau^{\mathrm{end}}_{j,h}<t_v,\ i^{\mathrm{actual}}_{j,h}\ \text{observed}\}.
\label{eq:signal-calibration-set}
\end{equation}
Here $t_j$ and $t_v$ are the first days of the respective release months, and $\tau^{\mathrm{end}}_{j,h}$ is the last day of the target quarter. The canonical rule pooled single-mandate releases before May 2018 and from February 2024 onward. The dual rule used releases under the employment mandate from May 2018 until December 2023.

We used a canonical Taylor rule and augmented it with an unemployment gap during the dual-mandate period. For release $v$ and projection step $h$, the unsmoothed rule rate was
\begin{equation}
i^*_{v,h}=r^*+\pi_{v,h}+\lambda_\pi(\pi_{v,h}-\pi^*)+\lambda_y\hat y_{v,h}
          -D_v\phi_u(u_{v,h}-u^*).
\label{eq:signal-main}
\end{equation}
Here $\pi_{v,h}$, $\hat y_{v,h}$ and $u_{v,h}$ are the bank's forecasts of annual CPI inflation, the output gap and the unemployment rate. We fixed the neutral real rate $r^*$ at 1\% and the inflation target $\pi^*$ at 2\%. The weights $\lambda_\pi$ and $\lambda_y$ govern the responses to the inflation gap and the output gap. Setting $D_v=0$ gives the canonical rule. During the dual mandate ($D_v=1$), $\phi_u$ weights the deviation of forecast unemployment from its fitted reference $u^*$.

Starting from the OCR in force at release, $\tilde i_{v,0}=i_{v,0}$, we smoothed each rule path across successive projection steps according to Equation~\eqref{eq:signal-smoothing}.
\begin{equation}
\tilde i_{v,h}=\rho\,\tilde i_{v,h-1}+(1-\rho)i^*_{v,h}, \qquad h=1,\ldots,H.
\label{eq:signal-smoothing}
\end{equation}
The smoothing parameter $\rho$ is the weight on the preceding step's rate.

{Once a rule family had 18 eligible short-horizon observations, {the calibration selected its parameters jointly over the grid}. Until then we used the last available values, starting with a zero unemployment weight. Of the 19 releases evaluated, 13 used tuned parameters and six used the initial settings (Appendix~\ref{sec:appendix_taylor_details}). When the single mandate resumed, the canonical rule again drew on its own history.} {For forecast construction we treated the unemployment weight as a predictive coefficient. Allowing either sign let earlier forecast errors determine its direction. The historical rule {benchmark retained} the conventional nonnegative weight. With the subtraction convention in Equation~\eqref{eq:signal-main}, a negative weight raises the implied rate when the unemployment forecast rises, holding the other inputs fixed.} {For releases with sufficient history, the selected vector minimised mean absolute error over the eligible calibration observations,}
\begin{equation}
\hat{\theta}_{v,f} = \arg\min_{\theta \in \Theta_f} \frac{1}{|\mathcal{C}_{v,f}|} \sum_{(j,h)\in \mathcal{C}_{v,f}} \left| \tilde{i}_{j,h}^{(f)}(\theta) - i^{\mathrm{actual}}_{j,h} \right|.
\label{eq:signal-calibration-loss}
\end{equation}

The hard-switch signal used the rule for the mandate in force. On the $k$th available release after a mandate change, starting at $k=1$, the incoming rule received weight $\min(1,k/4)$ under the linear bridge and $1-\exp(-k/2)$ under the inertial bridge. All three signals and their distances from the current and projected rates entered the mandate-specific correction. After each mandate change, the linear bridge switched fully to the incoming rule on the fourth release, while the inertial bridge still gave some weight to the outgoing rule (Supporting Figure~\ref{fig:bridges}).

\subsection[Estimating the medium-horizon correction]{{Estimating the medium-horizon correction}}
\label{sec:ml_medium_horizon_method}
\subsubsection[Rolling forecasts and predictor sets]{{Rolling forecasts and predictor sets}}
{For the New Zealand mandate-specific correction, we pooled projection steps $h=4$--$6$ and used Huber regression to estimate the error in the published path. Huber regression limits the influence of unusually large past errors on the fitted correction. At each release the model learned from earlier medium-horizon forecasts whose target quarters had ended before the release month. We added half the estimated error to the published projection, subject to a limit of one percentage point in either direction.}

We compared each correction with the published projection and with a forecast holding the newly announced OCR constant.

\begin{figure}[htbp]
\centering
        \includegraphics[width=0.8\linewidth]{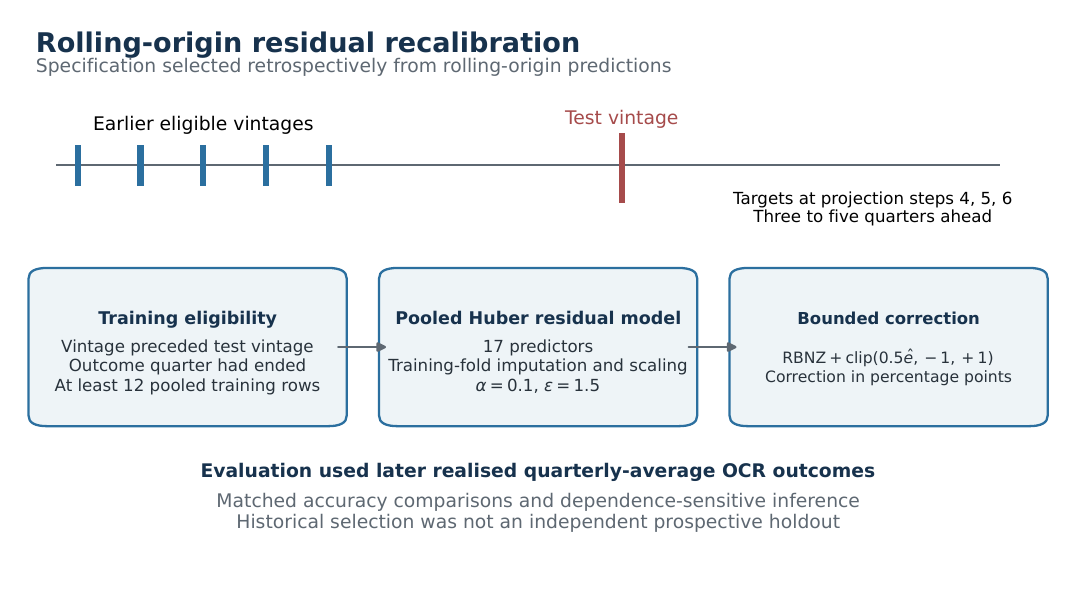}
        \caption{Rolling-origin medium-horizon recalibration design. For each held-out MPS vintage \(v_T\), models were trained only on earlier vintages whose target-quarter outcomes were already observable. {{The mandate-specific model used Huber regression to predict errors in the published path}} at \(h=4\)--\(6\), corresponding to three, four, and five quarters ahead, and applied a bounded correction to the RBNZ path.}
    \label{fig:rolling_origin_recalibration_design}
\end{figure}

{The evaluation included} 19 forecasts at $h=4$, 18 at $h=5$ and 17 at $h=6$. All three series began with the November 2019 vintage and ended with May 2025, February 2025 and November 2024, respectively. These 54 forecasts formed {the paired comparison of the published path and the mandate-specific correction}. Models with stricter horizon-specific training requirements were compared on smaller common samples where stated.
Figure~\ref{fig:rolling_origin_recalibration_design} summarises the rolling-origin design.

The corrections differ in the information they use (Table~\ref{tab:feature_sets}). We used the mandate-specific model in New Zealand. For the cross-country comparison, we fitted the rate-only, rate-plus-macro and portable specifications separately to each bank's own releases.

\begin{table}[!htbp]
\fontsize{9pt}{10pt}\selectfont
\centering
\caption{Information available to each correction at the forecast date.}
\label{tab:feature_sets}
\begin{tabularx}{\linewidth}{@{}lXl@{}}
\toprule
Correction & Predictors & Application \\
\midrule
Rate-only & Current and projected rate, their difference, and two horizon indicators & All three banks \\
Rate-plus-macro & Rate-only inputs plus forecasts of inflation, the output gap and unemployment & All three banks \\
Mandate-specific & Rate-plus-macro inputs plus three mandate-specific Taylor signals and their distances from the current and projected rates & New Zealand \\
Portable & Rate-plus-macro inputs plus the common Taylor signal and its distances from the current and projected rates & All three banks \\
\bottomrule
\end{tabularx}
\par\smallskip\begin{minipage}{.96\linewidth}\footnotesize We selected the New Zealand mandate-specific correction in the ten-candidate comparison. We specified the three common models for the subsequent cross-country evaluation. All four use penalised Huber regression.\end{minipage}
\end{table}

\subsubsection{{Candidate corrections and model selection}}\label{sec:candidate-selection}

All statistical learners predicted the residual relative to the published path,
\begin{equation}
e_{v,h}=i^{\mathrm{actual}}_{v,h}-i^{\mathrm{RBNZ}}_{v,h},
\end{equation}
{using only completed outcomes at vintage $v$. The ten candidates comprised two mean-bias corrections, four Ridge specifications, Elastic Net, Huber regression, {gradient boosting with depth-one regression trees} and a rule based on agreement between Ridge and Huber. {We used scikit-learn's \mbox{\texttt{GradientBoostingRegressor}} for both the pooled candidate and the supplementary horizon-specific model.} Both mean-bias candidates used half the estimated mean residual (Supporting Table~\ref{tab:full_candidates}). The supplementary horizon-specific mean-bias comparator in Table~\ref{tab:ml-corrected-pooled} used the full mean residual. The unshrunk horizon-specific Ridge and boosting models and the two intercept-and-slope benchmarks {in that table were also} supplementary comparisons.}

We selected the mandate-specific correction by comparing ten candidate specifications over the same historical evaluation period. All ten produced forecasts for 49 cases from 18 releases at nine to fifteen months. The selection adjustment covers those ten candidates. The earlier design choices and the later rate-only benchmark fall outside that comparison.

{The selected mandate-specific model used 17 predictors across three horizons. They comprised the current and projected OCR, three forecasts from the economic outlook, three mandate-specific Taylor signals, seven differences constructed from the policy rates and rule signals, and indicators for $h=5$ and $h=6$. The {differences measured} the change from the current to the projected OCR and the distances of each Taylor signal from both rates. The earliest fit had 12 observations from five releases for these 17 related predictors. The $\ell_2$ {penalty shrank the coefficients, limiting how far they could move} to fit that small training sample. The seven differences are linear combinations of five rate and rule levels, so the 17 predictor columns span at most ten dimensions. Including the differences changes how strongly the penalty shrinks these predictors. By the final fit, 66 observations from 23 releases were available.}

Within each training fold, missing predictor values were replaced by that fold's median and predictors were standardised. Huber residual regression used an intercept, $\ell_2$ penalty $\alpha=0.1$, robustness parameter $\epsilon=1.5$ and a 1,000-iteration limit to produce $\widehat e^H_{v,h}$. Scikit-learn's Huber estimator adds the penalty to the summed loss. We kept $\alpha$ fixed across releases and countries, so the penalty had less weight relative to the data as the training sample grew. The final forecast was
\begin{equation}
\widehat i^{\mathrm{cal}}_{v,h}=i^{\mathrm{RBNZ}}_{v,h}+
\operatorname{clip}\!\left(0.5\widehat e^{H}_{v,h},-1,1\right),
\label{eq:frozen_huber}
\end{equation}
{with rates in percentage points. Half-shrinkage retains half the fitted error and the cap limits the correction to one percentage point in either direction.}

We evaluated forecasts primarily by mean absolute error (MAE). We also calculated RMSE, mean signed error, median absolute error and the proportion of forecasts closer to the realised rate than the bank's path. We drew 10,000 bootstrap samples for inference. Resampling whole releases kept their horizons together, and moving blocks retained dependence across neighbouring releases.

Because model selection used the historical comparison, we also jointly assessed candidate selection and temporal dependence with a centred maximum-gain bootstrap over circular blocks of eligible vintages. Each draw retained all available horizons and all ten candidates together. {The reference analysis used blocks of three eligible releases. We varied block length from two to six and used single releases to examine the effect of treating origins as independent.} The bootstrap resampled differences in absolute forecast error. It therefore captured uncertainty in the gains across releases while holding the fitted forecasts fixed (Appendix~\ref{sec:appendix_ml_robustness}).

Sensitivity checks excluded COVID-period targets, refitted the same specification using quarter-end outcomes, omitted individual evaluation vintages without refitting, and split results by projected policy regime. In the quarter-end check, hyperparameters and Taylor features were unchanged.

{\subsection{Testing the correction in Sweden and Norway}\label{sec:nordic-method}
{The mandate-specific {rule followed} New Zealand's changes in employment objectives. For comparison across countries, we replaced its three Taylor signals with one portable signal based on forecast inflation, the inflation target then in force and the output gap. The neutral real rate was 1\% in all three countries. Sweden used CPI before September 2017 and CPIF thereafter. Norway used headline CPI, with a target of 2.5\% until March 2018 and 2\% thereafter. {We used the same fitting settings across countries and estimated the coefficients separately from each bank's earlier releases.}}

{For Sweden and Norway we matched the published forecasts to the calendar-day average of the effective policy rate in the target quarter, using outcomes through September 2026 \parencite{swarchive,noarchive}. Sweden had complete predictors for all 306 medium-horizon cases with observed outcomes. In Norway, 70 of 198 such cases lacked a complete unemployment path (Appendix~\ref{app:nordic-validation}). Training targets had to end before the actual publication date. To keep the New Zealand comparisons on the same forecasts as the mandate-specific model, we retained its release-month training convention and March 2026 outcome cutoff.}

{Within each country we compared three bounded Huber corrections on identical cases. The rate-only {model used} five inputs. The {rate-plus-macro model added} the three forecasts from the economic outlook, giving the same eight inputs as the New Zealand model without Taylor features. The {portable model added} the common rule rate and its distances from the current and projected rates. {All three pooled} the nine-, twelve- and fifteen-month {horizons, required} twelve completed training {cases, halved} the fitted {error and capped} the correction at one percentage point.}

{{We also tested whether forecast accuracy improved when we scaled} the change in the bank's projected rate from the rate at release. We estimated one multiplier from past realised changes in a regression through the origin and evaluated it with and without the adjustment limits.}

{{Before scoring, we specified the primary comparison as the portable correction's pooled MAE gain over each Nordic bank's published path.} We resampled blocks of calendar release quarters, retaining all forecasts from each sampled quarter. {We used a 97.5\% interval for each country to give approximate 95\% simultaneous coverage across Sweden and Norway.} We also compared the three banks descriptively over shared release-quarter and horizon combinations, giving each combination equal weight. The wider search across horizons was exploratory. Cross-country errors and gains are in basis points (100 bp equals one percentage point). Positive gains favour the correction.}}


\section{Results}
{We first examine the accuracy of the published New Zealand path across horizons, then the gains and losses from correcting it nine to fifteen months ahead. The final comparison uses the portable model to assess whether the New Zealand pattern also appears in Sweden and Norway.}

\subsection{Accuracy of the published OCR path}

Table~\ref{tab:eq1} shows how closely the published OCR projections tracked realised rate levels at each horizon. {The closest fit was in the quarter of release. At $h=1$,} the intercept was $-0.040$, the slope 1.005 and $R^2=0.999$. {Part of the release-quarter average was already observable when the RBNZ published its projection.} Fit remained high through $h=4$, then weakened. From $h=5$ to $h=13$, $R^2$ fell from 0.720 to 0.011 and the slope from 0.883 to 0.249; the intercept reached 1.574 percentage points. {At three years the published projection explained little of the variation in the realised rate.}
Using the releases with an observed outcome at each horizon, mean absolute error rose from 0.030 percentage points in the release quarter to 0.505, 0.758 and 0.995 at nine, twelve and fifteen months, respectively. At three years it reached 1.684 percentage points.

{\fontsize{9pt}{10pt}\selectfont

\begin{table}[htbp]
\fontsize{9pt}{10pt}\selectfont

    \centering
    \caption{Calibration and accuracy of the RBNZ's published OCR path for releases through February 2026 and outcomes observed through 2026 Q1.}
\begin{tabular}{rrrrrrr}
\toprule
$h$ & $N$ & $C_1$ & $C_2$ & $R^2$ & MAE (pp) & RMSE (pp) \\
\midrule
1  & 34 & $-0.040$ & 1.005 & 0.999 & 0.030 & 0.054 \\
2  & 33 & $-0.105$ & 1.008 & 0.990 & 0.111 & 0.188 \\
3  & 32 & $-0.071$ & 0.977 & 0.956 & 0.274 & 0.385 \\
4  & 31 &  0.022 & 0.939 & 0.862 & 0.505 & 0.675 \\
5  & 30 &  0.182 & 0.883 & 0.720 & 0.758 & 0.982 \\
6  & 29 &  0.336 & 0.825 & 0.564 & 0.995 & 1.274 \\
7  & 28 &  0.454 & 0.771 & 0.427 & 1.208 & 1.528 \\
8  & 27 &  0.510 & 0.732 & 0.331 & 1.375 & 1.700 \\
9  & 26 &  0.485 & 0.726 & 0.260 & 1.484 & 1.794 \\
10 & 25 &  0.419 & 0.726 & 0.213 & 1.504 & 1.807 \\
11 & 24 &  0.457 & 0.696 & 0.152 & 1.534 & 1.806 \\
12 & 23 &  0.818 & 0.549 & 0.073 & 1.609 & 1.844 \\
13 & 22 &  1.574 & 0.249 & 0.011 & 1.684 & 1.900 \\
\bottomrule
\end{tabular}
    \label{tab:eq1}
        \par\noindent\footnotesize Notes. MAE and RMSE are in percentage points (pp). The target is the daily weighted quarterly-average OCR. The joint tests used Newey--West standard errors to account for serial dependence.\par
\end{table}
}

\begin{figure}[htbp]
\centering
        \includegraphics[width=0.88\linewidth]{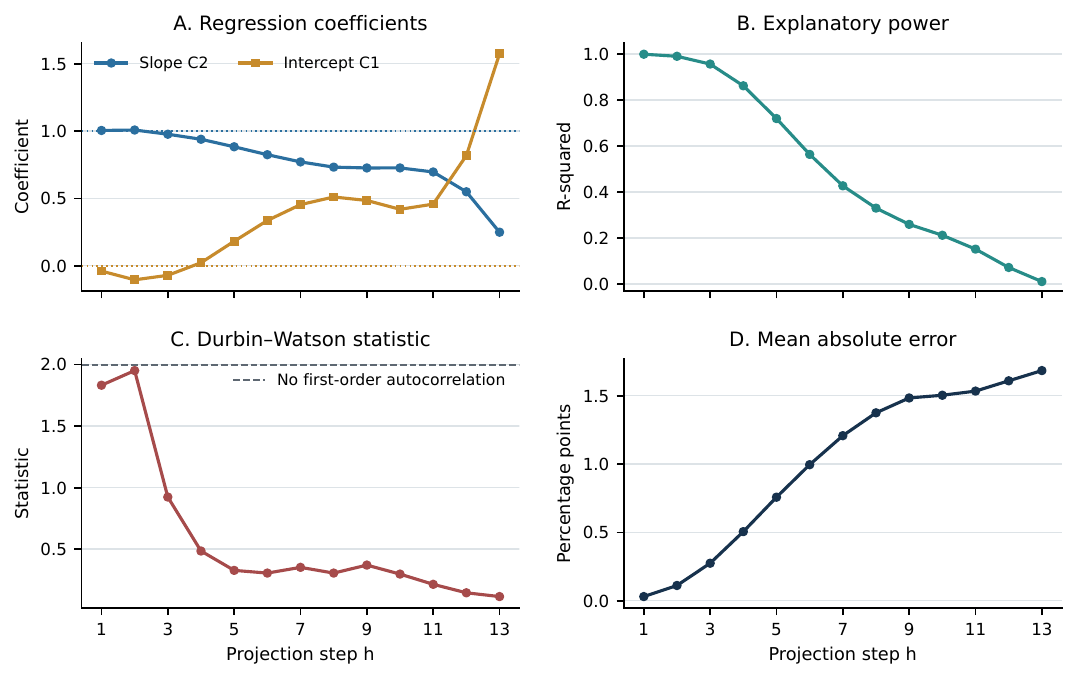}
        \caption{Mincer--Zarnowitz level-regression diagnostics by projection horizon.}
    \label{fig:ocr_at_h}
\end{figure}

The joint tests of centring and scaling ($C_1=0$, $C_2=1$) rejected exact calibration at both ends of the forecast horizon ($h=1,2,12,13$, all $p<0.05$) (Supporting Table~\ref{tab:mz_level_joint_tests_hac}). Even in the release quarter, where errors were very small, the published path departed detectably from exact calibration. Across horizons, the error and regression diagnostics answer different questions. MAE measures the average size of a miss, while the slope and $R^2$ describe how closely the projected levels track subsequent outcomes. Figure~\ref{fig:ocr_at_h} shows the decline in fit and rise in MAE across horizons, alongside persistence in the level-regression residuals.

At nine to fifteen months, between the horizons where the joint tests rejected, projected OCR levels remained associated with realised levels. The changes within those paths, however, understated the scale of the quarter-to-quarter moves. Across the three horizons, each additional basis point of projected change was associated with a further 3.0--3.5 basis points of realised change (Appendix~\ref{sec:change_accuracy}). Whether the same release's economic outlook implied a more accurate rate level depended on the Taylor rule. During the dual mandate, the published path had lower MAE than the canonical rule at all three horizons. The smoothed dual-mandate rule, fitted separately to the realised outcomes at each horizon, had lower MAE than the published path only at twelve and fifteen months (Appendix~\ref{sec:taylor_results}).

For the published path itself, the mean signed error across the 54 forecasts scored nine to fifteen months ahead was 0.012 percentage points (forecast minus outcome). Eight projections lay within five basis points of the release-day rate. Among the remaining forecasts, errors on projected cuts and increases largely offset one another. For the 15 forecasts of a decline greater than five basis points from the release-day OCR, the realised quarterly average fell 0.96 percentage points below the projection on average. For the 31 forecasts of a rise greater than five basis points, it exceeded the projection by 0.62 points.

\subsection[Correcting the New Zealand medium-horizon path]{{Correcting the New Zealand medium-horizon path}}
\label{sec:ml_medium_horizon_results}

On the 54 forecasts from 19 releases in Table~\ref{tab:ml-corrected-pooled}, Panel~A, the mandate-specific correction reduced mean absolute error from 0.991 to 0.595 percentage points. The rate-only correction, specified subsequently for the cross-country comparison, had the lowest MAE (0.556). The rate-only correction tended to project lower rates than those realised (mean signed error $-0.192$ percentage points). Although it had the lowest MAE, it beat the bank on 39 forecasts, compared with 43 for the mandate-specific correction. RMSE was similar for the rate-only and mandate-specific corrections (0.749 and 0.746, respectively).
In 20 of the 43 forecasts improved by the mandate-specific correction, the adjustment was directed away from the mean OCR of the preceding 20 completed quarters.

\begin{table}[htbp]
\fontsize{9pt}{10pt}\selectfont

\centering
\caption{Matched-sample medium-horizon recalibration and benchmark results, \(h=4\)--\(6\).}
\label{tab:ml-corrected-pooled}
\resizebox{0.8\linewidth}{!}{%
\begin{tabular}{lrrrrrr}
\toprule
Forecast & $N$ & MAE (pp) & RMSE (pp) & Bias (pp) & Win share & Gain (pp) \\
\midrule
\multicolumn{7}{l}{\textit{{Panel A. 54 paired forecasts for the mandate-specific correction}}} \\
\midrule
RBNZ projection & 54 & \textbf{0.991} & 1.210 & 0.012 & -- & -- \\
{{Mandate-specific correction}} & 54 & \textbf{0.595} & 0.746 & 0.025 & 0.796 & 0.395 \\
Rate-only correction & 54 & \textbf{0.556} & 0.749 & $-0.192$ & 0.722 & 0.435 \\
Pooled half-shrunk Ridge & 54 & 0.762 & 0.960 & $-0.371$ & 0.704 & 0.229 \\
No-change OCR & 54 & 1.624 & 1.941 & $-0.365$ & 0.185 & $-0.633$ \\
Pooled half-shrunk mean-bias correction & 54 & 1.106 & 1.344 & $-0.082$ & 0.130 & $-0.115$ \\
\midrule
\multicolumn{7}{l}{\textit{Panel B. 49 common candidate cases}} \\
\midrule
RBNZ projection & 49 & \textbf{1.019} & 1.249 & $-0.060$ & -- & -- \\
{{Mandate-specific correction}} & 49 & \textbf{0.623} & 0.773 & $-0.006$ & 0.776 & 0.396 \\
Rate-only correction & 49 & \textbf{0.594} & 0.783 & $-0.229$ & 0.694 & 0.425 \\
Pooled half-shrunk Ridge & 49 & 0.802 & 1.001 & $-0.448$ & 0.673 & 0.217 \\
No-change OCR & 49 & 1.713 & 2.023 & $-0.478$ & 0.163 & $-0.694$ \\
Pooled half-shrunk mean-bias correction & 49 & 1.160 & 1.399 & $-0.150$ & 0.041 & $-0.141$ \\
Unshrunk horizon-specific mean-bias correction & 49 & 1.302 & 1.580 & $-0.243$ & 0.082 & $-0.283$ \\
Unshrunk horizon-specific Ridge & 49 & 1.023 & 1.352 & $-0.809$ & 0.571 & $-0.004$ \\
Unshrunk horizon-specific shallow boosting & 49 & 1.104 & 1.376 & $-0.427$ & 0.388 & $-0.085$ \\
{Rolling intercept and slope} & {49} & {2.068} & {2.366} & {$-0.143$} & {0.061} & {$-1.049$} \\
{Rolling intercept and slope, shrunk} & {49} & {1.578} & {1.764} & {$-0.042$} & {0.061} & {$-0.560$} \\
\bottomrule
\end{tabular}}
\\
\begin{minipage}{0.96\linewidth}
\footnotesize Notes. In both panels the rate-only correction is a later benchmark, outside the ten-candidate selection exercise. Gains use unrounded errors. MAE gain is RBNZ absolute error minus calibrated absolute error, so positive values favour recalibration. Win share is the proportion of paired rows with lower calibrated absolute error. All forecasts within each panel use identical evaluation cases. Panel A contains 54 cases from 19 origins; Panel B contains 49 cases from 18 origins and matches the selection-adjustment sample. Bias is forecast minus realised OCR. No-change holds the OCR fixed at its release-day value. The pooled Ridge and pooled mean-bias corrections are half-shrunk and uncapped; {the mandate-specific correction is half-shrunk and capped} at one percentage point. {The horizon-specific mean-bias, Ridge and boosting comparators are unshrunk and uncapped. The shrunk intercept-and-slope benchmark assigns weight \(n/(n+10)\) to the fitted forecast and the remainder to the published path, with \(n\) eligible training observations at that horizon. {The three unshrunk horizon-specific comparators and both intercept-and-slope benchmarks are supplementary to the ten candidates in the selection exercise.}} Differences between rows can therefore reflect more than one design choice.
\end{minipage}
\end{table}

{The mandate-specific correction reduced MAE by 0.274 percentage points at nine months, 0.436 at twelve months and 0.488 at fifteen months. At the latter two horizons the reductions were 43.2\% and 36.5\%, respectively. Across those two horizons, MAE fell from 1.169 to 0.708 percentage points (39.5\%), and the correction improved 28 of 35 forecasts from 18 releases.}

\begin{figure}[htbp]
\centering
\includegraphics[width=0.98\linewidth]{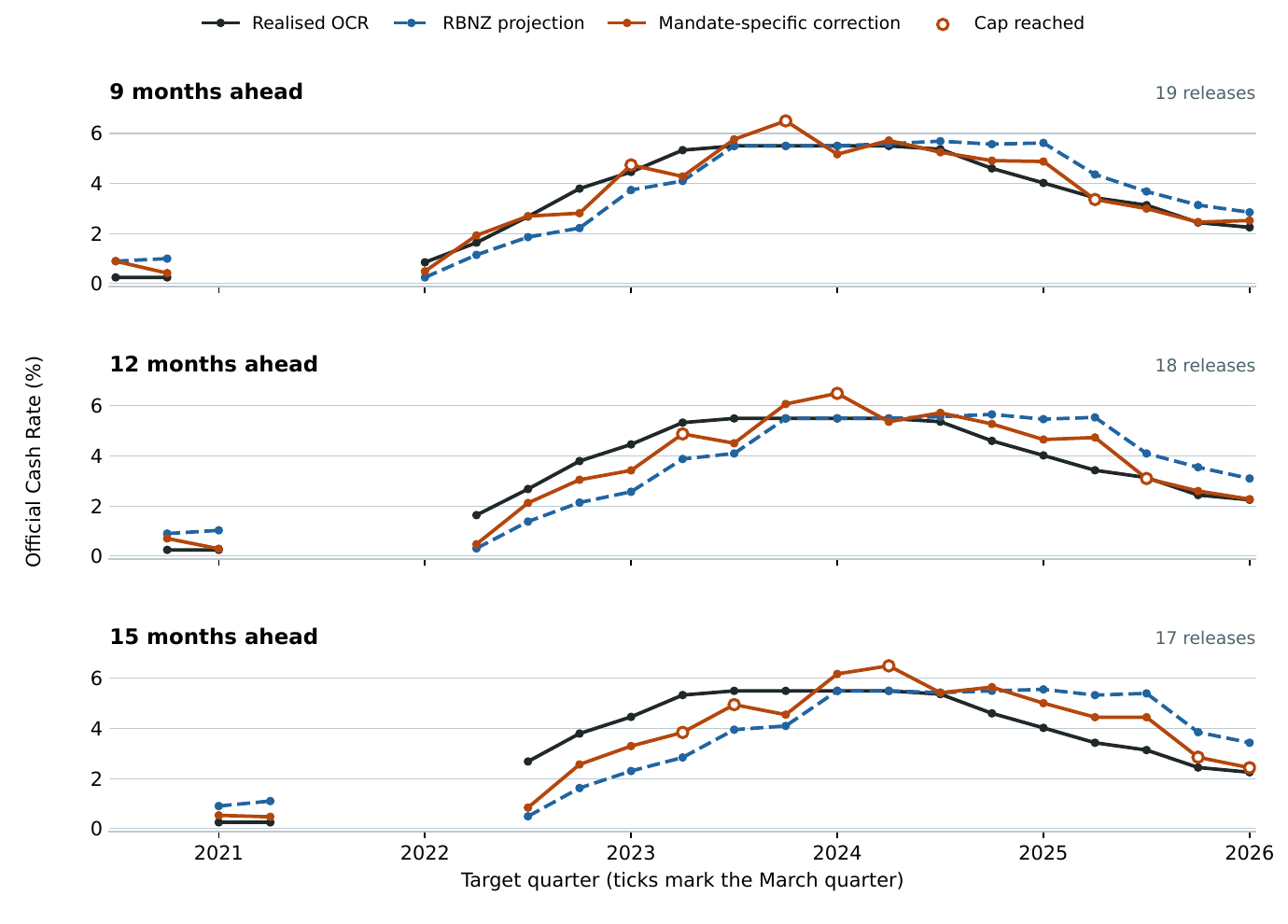}
\caption{{{Published and mandate-specific OCR forecasts issued between November 2019 and May 2025}, aligned by target quarter. Each panel compares forecasts made at the same lead with the realised quarterly-average OCR. Open circles mark the 11 forecasts for which the one-percentage-point cap bound. {Eight of those forecasts improved on the published path.} Breaks indicate target quarters without a matched forecast at that horizon.}}
\label{fig:medium_ocr_paths}
\end{figure}

{The paths in Figure~\ref{fig:medium_ocr_paths} show when those gains arose. At fifteen months, the correction brought the forecast closer to the realised OCR as rates rose in 2022--23 and as they fell in 2025. The February 2023 release illustrates what happened when the rate subsequently levelled off. The RBNZ projected 5.5\% at all three horizons, exactly the rate subsequently realised in each target quarter. The correction reached its upper limit and raised all three forecasts to 6.5\%. These three forecasts were the only capped adjustments that lost accuracy. The other eight capped adjustments improved on the published path. All 11 forecasts with larger absolute errors, including the three from February 2023, came from four consecutive releases between November 2022 and August 2023.}

\begin{figure}[htbp]
\centering
\includegraphics[width=0.96\linewidth]{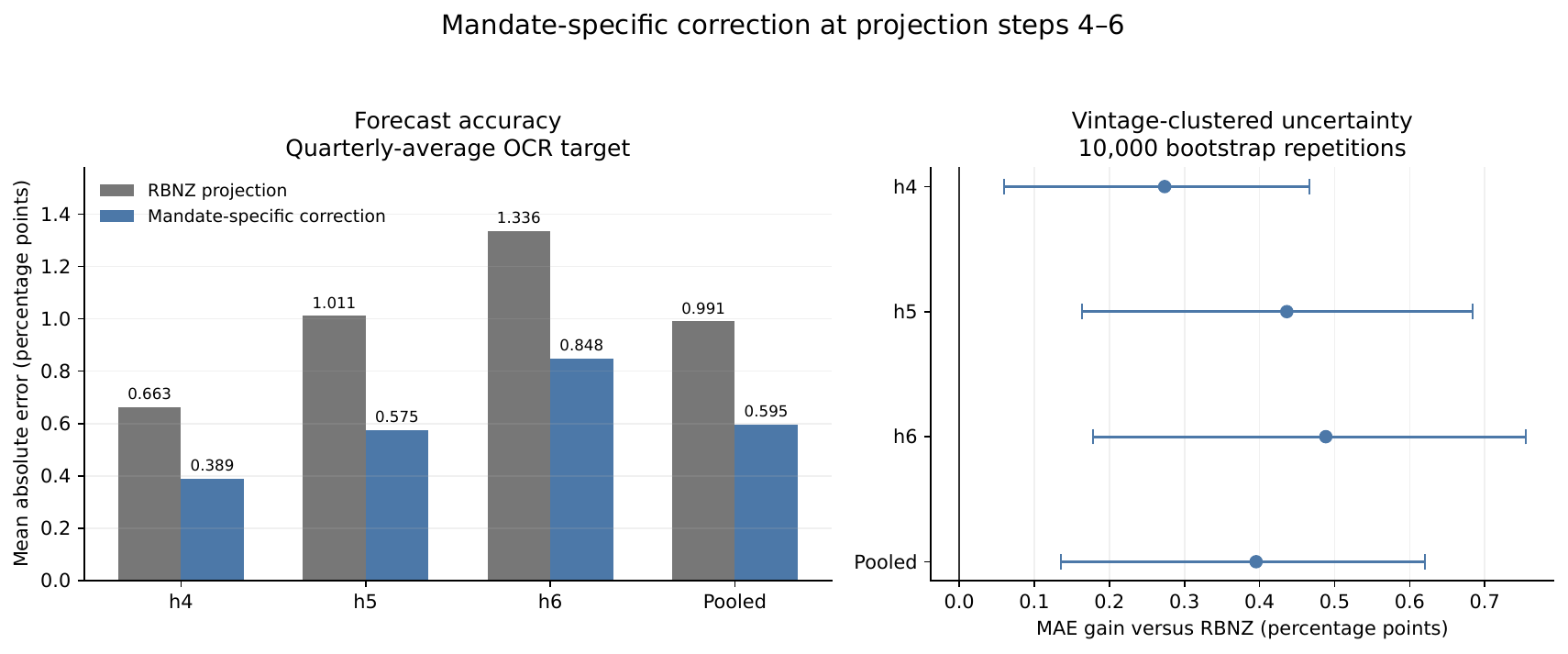}
\caption{Accuracy and conditional inference for the {{mandate-specific correction}} at projection steps \(h=4\)--\(6\). Error bars show vintage-cluster 95\% intervals for the MAE gain over the RBNZ projection. The plotted intervals hold the selected model fixed. On the 49 forecasts shared by all ten candidates, the selection-adjusted lower bound on the pooled gain fell just below zero for three-release blocks (Supporting Table~\ref{tab:selection_block_sensitivity}).}
\label{fig:ml_huber_main}
\end{figure}

The clustering of losses across releases matters for uncertainty in the pooled gain. We compared two ways of resampling the forecasts while holding the selected specification fixed. Resampling whole releases independently gave a pooled 95\% interval of [0.136, 0.620] percentage points for the mandate-specific MAE gain. Resampling blocks of adjacent releases widened the interval to [0.010, 0.717]. Figure~\ref{fig:ml_huber_main} shows the positive gain at each horizon with its vintage-cluster interval. The block intervals in Table~\ref{tab:ml-corrected-inference} included zero at nine months and had lower bounds just above zero at twelve and fifteen months.

\begin{table}[htbp]
\centering
\caption{Forecast-comparison inference for the {{mandate-specific correction}}.}
\label{tab:ml-corrected-inference}
\begin{tabular}{rrrrrr}
\toprule
$h$ & $N$ & Mean gain & Win share & Vintage CI & Block CI \\
\midrule
4 & 19 & 0.274 & 0.789 & [0.060, 0.466] & [$-0.064$, 0.535] \\
5 & 18 & 0.436 & 0.778 & [0.164, 0.683] & [0.003, 0.771] \\
6 & 17 & 0.488 & 0.824 & [0.179, 0.754] & [0.005, 0.844] \\
Pooled & 54 & 0.395 & 0.796 & [0.136, 0.620] & [0.010, 0.717] \\
\bottomrule
\end{tabular}
\\
\begin{minipage}{0.96\linewidth}
\footnotesize Notes. Mean gain is the RBNZ absolute error minus calibrated absolute error. Intervals are 95\% percentile intervals from 10,000 resamples. Vintage resampling clusters the three horizons by forecast origin; the moving-block procedure uses blocks of three ordered eligible vintages. These intervals condition on the chosen specification. After adjustment for selection among ten candidates on 49 common forecasts, the simultaneous 95\% lower bound was $-0.011$ pp at the reference block length of three releases (global $p=0.055$) (Supporting Table~\ref{tab:selection_block_sensitivity}).
\end{minipage}
\end{table}

{{{Panel B of Table~\ref{tab:ml-corrected-pooled} compares the 49 forecasts}} from 18 releases for which every candidate had sufficient training data. The RBNZ projection had an MAE of 1.019 percentage points. The mandate-specific Huber correction had the lowest MAE among the ten candidates (0.623), followed by the Ridge--Huber agreement rule (0.631) (Supporting Table~\ref{tab:full_candidates}).}

{{On this common sample the mandate-specific correction reduced MAE by 0.396 percentage points. We allowed for selection among all ten candidates when estimating uncertainty in that gain.} Resampling blocks of three consecutive eligible releases gave a simultaneous 95\% lower bound of $-0.011$ percentage points {for its gain.} The global test of the null that no challenger improves expected accuracy gave \(p=0.055\). As block length increased from two to six releases, the lower bound fell from 0.040 to $-0.069$ and the global \(p\)-value rose from 0.031 to 0.080 (Supporting Table~\ref{tab:selection_block_sensitivity}). The historical gain was positive, but evidence for an improvement in expected accuracy depended on how many consecutive releases were resampled together.}

{Two supplementary benchmarks tested whether recalibrating the projected level alone would suffice on these same forecasts. At each horizon, we estimated an intercept and slope from earlier projections and their realised rates. This adjustment had an MAE of 2.068 percentage points. Shrinking the fitted forecast towards the published path lowered MAE to 1.578, still above the MAE of 1.019 for the published path.}

{For the 54 forecasts scored for the mandate-specific correction, the MAE gain was positive within each group of projected moves (easing, flat and tightening). We also examined its sensitivity to the evaluation period, the definition of the target and individual releases. Six forecasts had targets between 2020Q2 and 2021Q4. Excluding those six left 48 forecasts and a pooled MAE gain of 0.392 percentage points.} Refitting the same specification to quarter-end outcomes gave a gain of 0.416, with hyperparameters and Taylor features unchanged. Omitting one vintage's evaluation cases at a time, without refitting, yielded gains between 0.364 and 0.477 percentage points (Supporting Table~\ref{tab:appendix_ml_corrected_full}).

{{To show how forecast accuracy changed when we varied one component of the mandate-specific correction at a time, Table}~\ref{tab:matched-ablations} {reports the difference in MAE between each variant and the full correction on matched forecasts.} Removing the Taylor signals and their differences leaves the rate-plus-macro model. Other variants remove either half-shrinkage or the cap, or replace Huber with squared-loss Ridge ($\alpha=0.1$) while retaining both limits.}

\begin{table}[htbp]
\fontsize{9pt}{10pt}\selectfont

\centering
\caption{{Changing one component at a time in the }{{mandate-specific correction}}, \(h=4\)--\(6\).}
\label{tab:matched-ablations}
\begin{tabular}{lrrrr}
\toprule
Specification & MAE & RMSE & Bias & $\Delta$MAE \\
\midrule
\multicolumn{5}{l}{\textit{A. 54 cases, 19 origins}} \\
{Mandate-specific correction }& 0.595 & 0.746 & 0.025 & 0.000 \\
Without Taylor features & 0.654 & 0.823 & $-0.074$ & \textbf{0.059} \\
Without shrinkage & 0.564 & 0.690 & 0.004 & $\boldsymbol{-0.031}$ \\
Without cap & 0.616 & 0.790 & 0.049 & 0.021 \\
Squared-loss Ridge & 0.603 & 0.760 & $-0.061$ & 0.007 \\
\midrule
\multicolumn{5}{l}{\textit{B. 49 cases, 18 origins}} \\
{Mandate-specific correction }& 0.623 & 0.773 & $-0.006$ & 0.000 \\
Without Taylor features & 0.676 & 0.849 & $-0.126$ & \textbf{0.053} \\
Without shrinkage & 0.594 & 0.716 & $-0.004$ & $\boldsymbol{-0.029}$ \\
Without cap & 0.646 & 0.820 & 0.021 & 0.023 \\
Horizon-specific Huber & 0.649 & 0.772 & $-0.048$ & 0.026 \\
Squared-loss Ridge & 0.629 & 0.789 & $-0.103$ & 0.006 \\
\bottomrule
\end{tabular}
\\
\begin{minipage}{0.96\linewidth}
\footnotesize Notes. Differences use unrounded errors. Bold differences show the effects of removing the Taylor features or shrinkage. Each panel uses identical forecast cases for all listed specifications. $\Delta$MAE is variant MAE {{minus the mandate-specific correction's MAE}}; positive values indicate worse accuracy after the change. Bias is forecast minus realised OCR. RBNZ MAE was 0.991 in Panel A and 1.019 in Panel B. The horizon-specific variant lacks sufficient training observations for five Panel A cases. {Each comparison varies one component with the other settings held fixed. These exploratory estimates omit interactions and carry no adjustment for model selection.}
\end{minipage}
\end{table}

{On the 54 paired forecasts, the rate-plus-macro model retained about 85\% of the mandate-specific model's gain over the bank. Adding the mandate-specific Taylor signals lowered observed MAE by a further 0.059 percentage points, from 0.654 to 0.595. This comparison reflects both the extra rule predictors and the penalty applied to them. With the predictors and both adjustment limits held fixed, squared-loss Ridge came within 0.007 percentage points of Huber. Their larger difference in Table~\ref{tab:ml-corrected-pooled} also reflects differences in the penalty and cap.}
In 12 of the 13 dual-mandate evaluation releases, a higher unemployment forecast implied a higher rule rate with other inputs held fixed. Unemployment was forecast below its fitted reference of 5.5\% at those releases, so the employment term lowered the unsmoothed rule rate by 0.53 percentage points on average across their 36 medium-horizon forecasts.

{Removing the cap raised MAE to 0.616, while applying the full estimated correction without half-shrinkage lowered it to 0.564. Without half-shrinkage the cap bound on 35 of 54 forecasts, compared with 11 under half-shrinkage.}

{Pooling across horizons affected how many forecasts could be evaluated. Fitting each horizon separately required six eligible training observations per horizon. On the 49 forecasts available for both designs, {pooling lowered MAE for the mandate-specific correction} from 0.649 to 0.623.}

Rate-only MAE was 0.039 percentage points lower than mandate-specific MAE on the same 54 forecasts (Table~\ref{tab:ml-corrected-pooled}). With four-quarter blocks, the paired 95\% interval for the rate-only advantage over the mandate-specific correction was $[-6.0,14.0]$ bp. The corresponding interval for the 5.9 bp gain from adding the mandate-specific Taylor signals to the rate-plus-macro model was $[-3.8,16.5]$ bp. Both intervals included zero with four-quarter and six-quarter blocks, so neither comparison established an advantage in expected accuracy (Supporting Table~\ref{tab:nz-paired}).


{\subsection{External evaluation in Sweden and Norway}\label{sec:nordic-transfer}
{The portable correction replaces New Zealand's mandate-specific signals with a common Taylor rule. We fitted the correction separately using each bank's earlier releases. At nine to fifteen months it reduced MAE by 22.6 bp in the New Zealand development sample but increased it by 14.8 bp in Sweden and 23.2 bp in Norway (Table~\ref{tab:nordic-transfer}, Panel A). With four-quarter blocks, approximate simultaneous 95\% intervals for the portable model's gain were $[-28.6,-1.8]$ bp in Sweden and $[-48.2,-2.1]$ bp in Norway. Both four-quarter intervals placed the portable correction behind the published path. In Norway the twelve-quarter interval extended just above zero ($[-54.4,+0.2]$ bp), so the evidence for a loss there was sensitive to block length.}

\begin{table}[htbp]\centering
\caption{Matched forecasts nine to fifteen months ahead. Errors and gains are in basis points.}\label{tab:nordic-transfer}
\small
\begin{tabular}{@{}lrrrrrrr@{}}\toprule
Country & Cases & Releases & Bank & Rate-only & Rate + macro & Portable & Bank $-$ portable \\
\midrule
\multicolumn{8}{@{}l}{{Panel A. All eligible forecasts within each country}}\\
New Zealand & 54 & 19 & 99.1 & 55.6 & 65.4 & 76.5 & $\boldsymbol{+22.6}$ \\
Sweden & 273 & 92 & 46.1 & 54.9 & 64.6 & 60.9 & $\boldsymbol{-14.8}$ \\
Norway & 102 & 35 & 44.3 & 54.7 & 66.3 & 67.5 & $\boldsymbol{-23.2}$ \\
\midrule
\multicolumn{8}{@{}l}{{Panel B. Release quarters and horizons shared by all three countries}}\\
New Zealand & 51 & 18 & 100.2 & 58.7 & 68.2 & 80.6 & $\boldsymbol{+19.6}$ \\
Sweden & 63 & 22 & 88.2 & 87.8 & 89.3 & 103.5 & $\boldsymbol{-15.2}$ \\
Norway & 51 & 18 & 57.8 & 78.6 & 99.3 & 100.7 & $\boldsymbol{-42.9}$ \\
\bottomrule\end{tabular}
\par\smallskip\begin{minipage}{.96\linewidth}\footnotesize
All four MAEs in a row use the same cases. The gain in bold is bank MAE less portable MAE before rounding. {Panel A weights forecasts equally. In the descriptive comparison in Panel B, we average absolute errors within each country's release-quarter and horizon combinations, then weight the 51 shared combinations equally (18 release quarters, 2019 Q4 to 2025 Q2). Cases and releases are counts before averaging.} On the same 54 New Zealand forecasts as the portable model in Panel A, the original mandate-specific model attained an MAE of 59.5 bp. The selection comparison for that model used 49 shared forecasts.\end{minipage}
\end{table}

Both Nordic banks had lower MAE than any of the three corrections over their full national samples. Adding the portable Taylor predictors to the rate-plus-macro model lowered MAE by 3.7 basis points in Sweden and raised it by 1.2 in Norway and 11.0 in New Zealand. In all three countries the intervals for the change in MAE included zero, leaving the additional predictive value of the portable Taylor signals uncertain.

{We also tested a simpler correction that used the size of the projected move alone. To assess whether rescaling could correct understated moves, we multiplied each bank's projected change from the release-day rate by a coefficient estimated from earlier releases. In New Zealand this unrestricted multiplier gained only 1.9 bp over the published path. Halving and bounding that adjustment raised its gain to 21.0 bp. In both Nordic countries the published path had lower MAE than either multiplier.}

{{The national samples covered different periods, so we repeated the comparison over a common set of release quarters and forecast horizons.} Panel B of Table~\ref{tab:nordic-transfer} gives equal weight to the 51 release-quarter and horizon combinations shared by all three banks. Each correction still used its own bank's training history. Sweden contributes 63 forecasts because some combinations include multiple releases. In Sweden the rate-only correction nearly matched the published path on these shared dates (87.8 versus 88.2 bp MAE). The portable correction still improved on the published path only in New Zealand.}

Within the primary window, the portable correction in New Zealand gained 15.7, 23.0 and 30.0 bp at nine, twelve and fifteen months. Across the full set of horizons, Figure~\ref{fig:nordic-horizons} shows where the ranking changed. At 27--36 months the Swedish correction gained 40--54 bp over the Riksbank, although an unchanged release-day rate had lower MAE at all four horizons. At three years, holding the Swedish rate fixed gave an MAE of 132.3 bp, compared with 141.2 bp for the correction on the same 68 forecasts (Supporting Table~\ref{tab:nordic-horizons}). In Norway the published path had lower MAE than the portable correction at every horizon on the forecasts eligible at that horizon.

\begin{figure}[htbp]\centering
\includegraphics[width=\linewidth,height=.245\textheight,keepaspectratio]{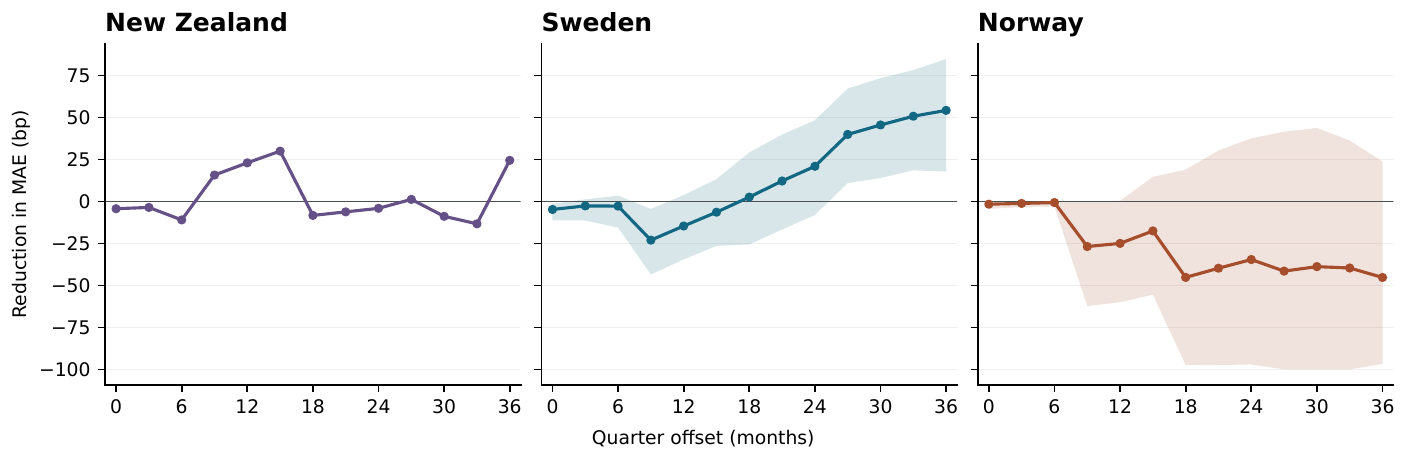}
\caption{Reduction in mean absolute error (MAE) relative to each bank's published path, measured in basis points (bp). Positive values favour the portable correction. The New Zealand line shows historical gains at each horizon in the country where the procedure was developed. The New Zealand estimate at 36 months uses one forecast from each of seven releases. Confidence bands are shown only for the two external evaluations, Sweden and Norway. They give approximate simultaneous 95\% coverage across all 26 country--horizon comparisons (250,000 draws, four-quarter blocks). The primary comparison spans nine to fifteen months.}\label{fig:nordic-horizons}
\end{figure}
\FloatBarrier
}

\section{Discussion}\label{sec:discussion}

At nine to fifteen months, the RBNZ's published path understated both rate increases and rate cuts on average, so signed errors largely cancelled and masked how far the realised OCR moved in either direction. A rate-only correction built from current and projected rates reduced New Zealand mean absolute error by 43.5 basis points over the published path. Across all three countries, however, adding the raw economic outlook to that rate-only correction increased observed MAE. In the full Swedish and Norwegian samples, the published paths had lower MAE than all three corrections at those horizons.

\subsection[What the New Zealand path revealed]{What the New Zealand path revealed}

Release-quarter errors were smallest because part of the quarterly average was already known, and accuracy declined with horizon just as it had for the RBNZ's earlier 90-day bill rate projections \parencite{Goodhart2011Interest}. At medium horizons, scaling the projected move by a single multiplier reduced MAE by only 1.9 basis points. Halving and bounding that adjustment raised the gain to 21.0 basis points, yet still fell well short of the rate-only correction, which also used the current and projected rate levels and the forecast horizon. Nor did the mandate-specific correction improve forecasts simply by pulling them towards recent averages: almost half its successful adjustments pointed away from the recent mean.

The Taylor signals recovered some of the accuracy lost when the raw economic outlook was added to the rate-only model, lowering observed MAE over the rate-plus-macro specification by 5.9 basis points. The rate-only model still had lower MAE than the full mandate-specific correction by 3.9 basis points. Both paired intervals included zero. Neither comparison established an advantage in expected accuracy. Adding the signals also changed how the penalty weighted related predictors. The employment term illustrates this attribution problem. At most dual-mandate releases, higher forecast unemployment implied a higher rule rate with other inputs held fixed; with the neutral rate fixed and unemployment below its fitted reference, the term shifted the rule rate down. That downward shift is one possible source of predictive value, but the comparison cannot isolate a contribution from employment or identify the Bank's response to unemployment.

\subsection[What transferred across banks]{What transferred across banks}

Local estimation did not reproduce the New Zealand gain in either Nordic country (Table~\ref{tab:nordic-transfer}). Even the rate-only correction increased MAE over the published path by 8.8 basis points in Sweden and 10.4 in Norway, while the portable correction increased observed error in both countries---though in Norway the interval crossed zero with twelve-quarter blocks, leaving the evidence for a loss there sensitive to block length. Adding the raw economic outlook to the rate-only model increased MAE by 9.8 basis points in New Zealand, 9.7 in Sweden and 11.6 in Norway. One possibility is that the path already conveys much of the relevant outlook; another is that the available releases give too little information to estimate the separate contribution of correlated predictors reliably (Section~\ref{sec:forecast-efficiency}). \textcite{bjornland2020} found that international indicators helped anticipate revisions to these banks' paths. Our portable specification uses each bank's own published outlook to predict the rate ultimately realised. The Riksbank likewise reported smaller errors for its published path than for updates from two internal models in a comparison covering different forecasts and models \parencite{riksbank2026}.

At longer horizons, the choice of benchmark changes what counts as an improvement. Both Nordic paths beat an unchanged release-day rate at three, six and nine months, as in \textcite[Tables~2--3]{kool2012utrecht}, whereas in Sweden that ranking reversed at two years---consistent with \textcite{nordstrom2020}, who used RMSE. That persistence benchmark is sharpest during Sweden's low-rate years, where \textcite{alsterlind2017} documented overprediction: for target quarters in 2014--19, the Riksbank's 32 three-year forecasts averaged 230 basis points above the realised rate, and while the portable correction reduced MAE over the published path, holding the rate fixed at release reduced it further (Appendix~\ref{sec:nordic-episodes}).

In Norway, the direction of error itself changed across policy episodes. Earlier evidence that Norges Bank understated both increases and cuts allows for misses in either direction \parencite{skrefsrud2024}. Consistent with the longer-horizon evidence of \textcite{Frenkel2022Testing}, Norges Bank overpredicted on average across eighteen three-year forecasts with targets in 2011--16; for the eleven forecasts with targets in 2024--26, by contrast, realised rates averaged 199 basis points above the path. In the earlier training cases, realised rates had averaged below the published path. In all eleven later cases, the correction lowered a projection that was already below the realised rate. Each adjustment therefore widened the miss.

\subsection[Implications and limits]{Implications and limits}\label{sec:future}

For a treasurer assessing refinancing costs, the published path and the rate-only correction give two scenarios for the policy-rate component. Operationally, the rate-only correction requires only the current rate, the published path and past releases with completed outcomes, whereas the outlook-based correction also requires vintage economic forecasts and the mandate in force---extra inputs that brought no further reduction in New Zealand MAE. Practical value also depends on how misses are weighed: MAE gives equal weight to errors above and below the realised rate, whereas a borrower may be more exposed to an unexpectedly high rate. Because we did not compare either forecast with swap pricing or realised borrowing costs, the accuracy gains do not establish savings from a refinancing decision.

How much of the New Zealand gain will persist out of sample remains uncertain. The 19 releases include forecasts that share target quarters and policy episodes; selecting the best of ten candidates on the same history can overstate its advantage, while treating neighbouring releases as independent understates uncertainty. On the 49 forecasts shared by all candidates, the simultaneous 95\% lower bound on the selected model's gain fell below zero with both three-release blocks ($-0.011$ percentage points) and six-release blocks ($-0.069$) (Supporting Table~\ref{tab:selection_block_sensitivity}). The rate-only benchmark was specified later and lies outside that adjustment, so while its lower observed MAE makes it a useful comparator, the paired evidence does not establish that it will outperform the mandate-specific correction.

Two further boundaries qualify how these comparisons should be interpreted. First, the committee sees more than the published outlook while the realised quarterly-average rate reflects news arriving after release; errors against that target therefore measure a reader's forecast accuracy without establishing whether the committee chose the right policy, and any comparison with market or private forecasts would require matched information dates, rate definitions and target quarters. Second, although matching release quarters and horizons preserved the direction of the portable correction's gains and losses---bringing only the Swedish rate-only forecast close to the bank on shared dates---the banks' training histories still give different weight to earlier low-rate episodes, so the comparison cannot identify the reason for the national rankings.

To test whether the outlook adds predictive value in future New Zealand releases, we would fix both correction specifications in advance, record their forecasts alongside the published path at each new release and compare their absolute errors as the target quarters close.

\section{Conclusion}\label{sec:conclusion}

In New Zealand, readers could improve on the Reserve Bank's published OCR path nine to fifteen months ahead using past forecast errors and the rates available at release. Incorporating the Bank's economic outlook did not improve on that rate-only benchmark in the historical sample. Projected increases and cuts were both too small on average, yet their errors largely cancelled in the signed mean. The correction using the outlook and a mandate-specific Taylor rule brought 43 of 54 forecasts closer to the realised quarterly-average OCR. The rate-only correction had the lowest mean absolute error, 3.9 basis points below the mandate-specific correction, although it tended to underestimate the realised rate and beat the Bank on fewer forecasts. The paired comparison left that margin uncertain. Separately, after accounting for model selection and dependence across releases, we could not establish that the mandate-specific correction improved expected accuracy over the published path.

Over their full national samples, the Swedish and Norwegian central banks outperformed all three locally fitted corrections at the same horizons. The common Taylor-rule correction still improved on the published path only in New Zealand when the comparison was restricted to shared release quarters and horizons. Across all three countries, adding the raw economic outlook to the rate-only correction increased mean absolute error. A prospective test would fix both New Zealand correction specifications in advance, record their forecasts alongside the published path at each release and score all three as the target quarters close. For forecasters, the published path is the benchmark for judging whether recalibration helps. The rate-only correction is the benchmark for judging what the outlook adds.

\section*{{Abbreviations}}
\begin{center}
\small

\begin{tabular}{@{}ll@{}}
\toprule
Abbreviation & Meaning \\
\midrule
bp & Basis points \\
CI & Confidence interval \\
CPI & Consumer price index \\
CPIF & CPI with a fixed interest rate (Sweden) \\
MAE & Mean absolute error \\
MPS & Monetary Policy Statement \\
OCR & Official Cash Rate \\
RBNZ & Reserve Bank of New Zealand \\
pp & Percentage points \\
RMSE & Root mean squared error \\
\bottomrule
\end{tabular}
\end{center}

\section*{{Declaration of competing interests}}

{The author co-leads \href{https://www.gdplive.org/}{GDPLive}, a publicly available New Zealand economic forecasting platform, whose work includes OCR forecasting, and the development of the platform's machine-learning models and underlying software. GDPLive provided no funding for this research. Its published forecasts do not use the methods evaluated here. This study and its experiments used no data from GDPLive.}

\section*{Data Availability}

The forecast data for New Zealand, Sweden and Norway, the realised policy rates and the forecast cases used in the study are available at \url{https://github.com/teosusnjak/OCR-Forecasting-Datasets}. The repository includes the saved forecasts and a notebook for exploring the data. The archived forecasts can be used to reproduce the reported errors. The full estimation and bootstrap scripts are not included in this release.

{{The RBNZ's historical archive links OCR decisions to the relevant releases. Each MPS links to the forecasts published with the decision, as in the \href{https://www.rbnz.govt.nz/monetary-policy/monetary-policy-statement/monetary-policy-statements/2016/nov/monetary-policy-statement-november-2016}{November 2016 release}} \parencite{RBNZDecisionsArchive}. For each New Zealand release and target quarter, the dataset gives the forecast horizon, the published OCR path, the accompanying forecasts for inflation, the output gap and unemployment, the OCR at release and the realised quarterly-average OCR.}
{Sveriges Riksbank provides its \href{https://www.riksbank.se/globalassets/media/statistik/makro/eng/forecasts-and-outcomes-2007-2014.xlsx}{2007--2014 forecasts}, \href{https://www.riksbank.se/globalassets/media/statistik/makro/eng/outcome-and-forecasts.xlsx}{later forecasts} and \href{https://api.riksbank.se/swea/v1/Observations/SECBREPOEFF/2005-01-01/2026-12-03}{effective policy rate} \parencite{swarchive}. Norges Bank provides the \href{https://www.norges-bank.no/en/news-events/publications/Monetary-Policy-Report/}{release-specific forecasts} and \href{https://data.norges-bank.no/api/data/IR/B.KPRA.SD?format=csv\&startPeriod=2005-01-01\&endPeriod=2026-12-03}{sight deposit rate} \parencite{noarchive}.}

\section*{Ethics statement}

The study used publicly available central bank forecasts and aggregate economic series. It involved no human participants or individual-level records.

\section*{Use of Generative AI}

{The author used various OpenAI models, including Codex, as well as models from Anthropic and Google's Gemini family, to help develop and review code, outline software development tasks and prepare figures, and edit the manuscript's language. These tools also assisted the author in reviewing and validating the analyses and revising the interpretation of the results. The author reviewed the generated material, checked the reported results against the underlying analyses, and takes full responsibility for the manuscript.}

\section*{Supporting information}
\setcounter{figure}{0}
\setcounter{table}{0}
\setcounter{equation}{0}
\renewcommand{\thefigure}{S\arabic{figure}}
\renewcommand{\thetable}{S\arabic{table}}
\renewcommand{\theequation}{S\arabic{equation}}
\renewcommand{\theHfigure}{support.\arabic{figure}}
\renewcommand{\theHtable}{support.\arabic{table}}
\renewcommand{\theHequation}{support.\arabic{equation}}
\appendix
\section{Appendix. Robust Mincer--Zarnowitz Inference}
\label{sec:appendix_mz_robust}

Table~\ref{tab:mz_level_joint_tests_hac} reports {joint Mincer--Zarnowitz tests of centring and scaling} for the level regressions in Table~\ref{tab:eq1}. The null $C_1=0,C_2=1$ tests centring and scaling against realised OCR at each horizon. We reported conventional and HAC/Newey--West p-values, treating HAC estimates as primary because errors were serially persistent and projection horizons overlapped.

\begin{table}[htbp]
\fontsize{9pt}{10pt}\selectfont

    \centering
    \caption{{Joint tests of centring and scaling in the Mincer--Zarnowitz level regressions, with HAC inference.}}
\begin{tabular}{rrrrrrrr}
\toprule
$h$ & $N$ & $C_1$ & $C_2$ & HAC s.e.($C_1$) & HAC s.e.($C_2$) & Joint OLS $p$ & Joint HAC $p$ \\
\midrule
1 & 34 & -0.04 & 1.00 & 0.017 & 0.004 & 0.004 & 0.008 \\
2 & 33 & -0.10 & 1.01 & 0.065 & 0.019 & 0.030 & 0.034 \\
3 & 32 & -0.07 & 0.98 & 0.152 & 0.048 & 0.108 & 0.322 \\
4 & 31 &  0.02 & 0.94 & 0.301 & 0.093 & 0.325 & 0.669 \\
5 & 30 &  0.18 & 0.88 & 0.471 & 0.138 & 0.385 & 0.671 \\
6 & 29 &  0.34 & 0.82 & 0.642 & 0.173 & 0.367 & 0.583 \\
7 & 28 &  0.45 & 0.77 & 0.790 & 0.198 & 0.352 & 0.490 \\
8 & 27 &  0.51 & 0.73 & 0.907 & 0.211 & 0.351 & 0.397 \\
9 & 26 &  0.48 & 0.73 & 1.018 & 0.216 & 0.434 & 0.311 \\
10 & 25 & 0.42 & 0.73 & 1.117 & 0.233 & 0.469 & 0.242 \\
11 & 24 & 0.46 & 0.70 & 1.267 & 0.258 & 0.488 & 0.089 \\
12 & 23 & 0.82 & 0.55 & 1.467 & 0.307 & 0.432 & 0.008 \\
13 & 22 & 1.57 & 0.25 & 1.715 & 0.402 & 0.294 & 0.010 \\
\bottomrule
\end{tabular}
    \\
    \begin{minipage}{0.96\textwidth}
    \footnotesize Notes. The joint null is \(C_1=0, C_2=1\). HAC {standard errors used} Newey--West covariance estimates with lag length \(\max(1,h-1)\), reflecting the projection-step overlap implied by the horizon convention \(\text{quarters ahead}=h-1\).
    \end{minipage}
    \label{tab:mz_level_joint_tests_hac}
\end{table}

\subsection{{Ex post} diagnostics of interest-rate changes}
\label{sec:change_accuracy}

We used two {ex post} change regressions to examine how the scale of movements within published paths compared with realised changes. One {comparison used} the preceding target quarter's realised rate as its baseline. The {other used} the change between successive points on the published path. Let $q=q(v,h)$ be the target quarter, $y_q$ its realised quarterly-average OCR and $f_{v,h}$ the published projection. Table~\ref{tab:eq2} centred both the realised target and the projection on the previous target quarter's realised OCR,
\begin{equation}\label{eq:change_h0}
    y_q-y_{q-1}=C_1+C_2\left(f_{v,h}-y_{q-1}\right)+\epsilon_{v,h}.
\end{equation}
This baseline varied with the target quarter and was generally unavailable at the forecast vintage for later horizons. The regression therefore did not measure changes from the release-date OCR or real-time directional forecast skill. Slopes were near unity through $h=3$, negative at $h=4$--$9$, and close to zero thereafter. They described {ex post} scaling relative to the previous target quarter, not a structural inverse policy response.

Table~\ref{tab:eq3} compared adjacent realised changes with adjacent changes within the same projected path. Its row index $k$ denotes the transition from projection step $k$ to $k+1$,
\begin{equation}\label{eq:change_diff}
    OCR^{\text{actual}}_{v,k+1}-OCR^{\text{actual}}_{v,k}=C_1+C_2\left(OCR^{\text{RBNZ}}_{v,k+1}-OCR^{\text{RBNZ}}_{v,k}\right)+\nu_{v,k},\qquad k=1,\ldots,12.
\end{equation}
Here $C_2>1$ indicates larger realised changes per unit of projected change. Slopes were 3.003, 3.345 and 3.538 for transitions $k=3,4,5$, and were smaller at later transitions. {The two slopes can be reconciled by writing the first regression's predictor as}
\[
{f_{v,k+1}-y_{q-1}=(f_{v,k+1}-f_{v,k})-(y_{q-1}-f_{v,k}), \qquad h=k+1.}
\]
{The first term on the right is the projected step. The second is the previous quarter's forecast error, measured as the realised rate less its projection. At each of the three medium horizons, the next realised rate change had a larger positive covariance with the previous error than with the projected step. Subtracting that error therefore gave the first regression a negative slope even though the slope on the projected step was positive.}

\begin{table}[htbp]
    \centering
    \caption{{Ex post} changes relative to previous target-quarter realised OCR, projection steps $h=1$--$13$.}
    \begin{tabular}{rrrrrr}
\toprule
$h$ & $N$ & $C_1$ & $C_2$ & $R^2$ & Joint HAC $p$ \\
\midrule
1 & 33 & -0.028 &  1.013 & 0.989 & 0.011 \\
2 & 33 & -0.095 &  1.127 & 0.876 & 0.003 \\
3 & 32 & -0.152 &  1.099 & 0.400 & 0.125 \\
4 & 31 &  0.110 & -0.669 & 0.187 & $<0.001$ \\
5 & 30 &  0.079 & -0.554 & 0.468 & $<0.001$ \\
6 & 29 &  0.019 & -0.365 & 0.511 & $<0.001$ \\
7 & 28 & -0.037 & -0.247 & 0.498 & $<0.001$ \\
8 & 27 & -0.081 & -0.141 & 0.314 & $<0.001$ \\
9 & 26 & -0.106 & -0.096 & 0.194 & $<0.001$ \\
10 & 25 & -0.124 & -0.019 & 0.009 & $<0.001$ \\
11 & 24 & -0.099 & 0.009 & 0.001 & $<0.001$ \\
12 & 23 & -0.049 & 0.012 & 0.002 & $<0.001$ \\
13 & 22 & -0.003 & 0.014 & 0.002 & $<0.001$ \\
\bottomrule
\end{tabular}
    \begin{minipage}{0.96\textwidth}
    \footnotesize Notes. Joint HAC \(p\) tests \(C_1=0\) and \(C_2=1\), with Newey--West lag \(\max(1,h-1)\). The realised target is the daily weighted quarterly-average OCR.
    \end{minipage}
    \label{tab:eq2}
\end{table}

\begin{table}[htbp]
    \centering
    \caption{Adjacent path-change regressions for transitions $k=1$--$12$, from projection step $k$ to $k+1$.}
    \begin{tabular}{rrrrrr}
\toprule
{$k$} & $N$ & $C_1$ & $C_2$ & $R^2$ & Joint HAC $p$ \\
\midrule
1 & 33 & -0.064 & 1.136 & 0.910 & 0.031 \\
2 & 32 & -0.086 & 1.520 & 0.725 & 0.004 \\
3 & 31 & -0.068 & 3.003 & 0.728 & $<0.001$ \\
4 & 30 & -0.046 & 3.345 & 0.636 & 0.010 \\
5 & 29 & -0.057 & 3.538 & 0.711 & $<0.001$ \\
6 & 28 & -0.062 & 2.444 & 0.459 & 0.004 \\
7 & 27 & -0.072 & 1.899 & 0.450 & 0.019 \\
8 & 26 & -0.102 & 1.535 & 0.411 & 0.016 \\
9 & 25 & -0.125 & 1.285 & 0.348 & 0.006 \\
10 & 24 & -0.107 & 1.506 & 0.320 & 0.055 \\
11 & 23 & -0.069 & 1.843 & 0.302 & 0.207 \\
12 & 22 & -0.056 & 2.314 & 0.326 & 0.001 \\
\bottomrule
\end{tabular}
    \begin{minipage}{0.96\textwidth}
    \footnotesize Notes. Joint HAC $p$ tests $C_1=0,C_2=1$ with Newey--West lag $\max(1,k-1)$. These regressions describe {ex post} within-path change scaling.
    \end{minipage}
    \label{tab:eq3}
\end{table}

\section{Appendix. Data Source and Real-Time Sample Construction}
\label{sec:appendix_data_provenance}

{{The RBNZ first published an ordinary OCR path in November 2016.} August 2017 was the first release with all required macroeconomic inputs, followed by a gap in November 2017. Across the study period, 30 releases supplied at least one usable Taylor observation and 19 contributed scored mandate-specific forecasts (Table~\ref{tab:release_inventory}). The December 2014 and December 2015 releases in the broader archive reported short-term market rates, and {we could not identify an OCR projection in the August 2016 release}.}

{We calculated a Taylor signal for a target quarter only when the same release supplied an OCR projection and forecasts for inflation, the output gap and unemployment. Several early releases lacked an unemployment projection. We left these gaps unfilled. For the February, May, August and November releases, dating each target quarter by the first day of its final month identified the same completed quarters as using the quarter-end date.}

\begin{figure}[htbp]
\centering
        \includegraphics[width=\textwidth]{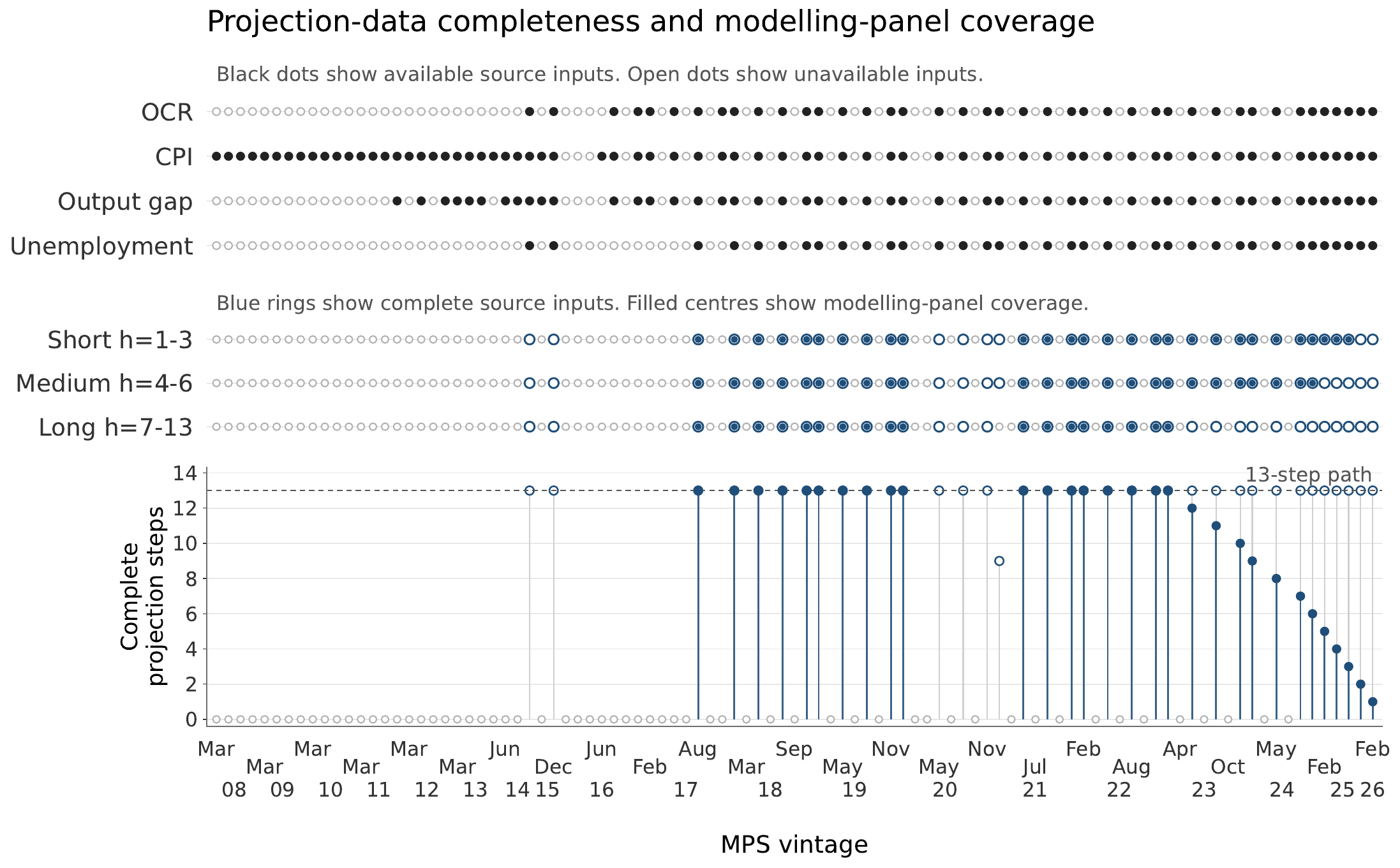}
\caption{Projection-data completeness and modelling-panel use by MPS vintage. Here $h$ denotes a projection step, with $h=1$ referring to the same quarter and quarters ahead equal to $h-1$. {The upper panel shows which inputs each vintage provided. Black dots mark available inputs and open dots mark missing inputs.} {The middle panel shows coverage by horizon band. Blue rings mark bands with complete source inputs through their final step. The bands are short} (\(h=1\)--\(3\)), medium (\(h=4\)--\(6\)), or long (\(h=7\)--\(13\)). Filled blue centres mark {bands that also entered} the Taylor-rule and machine-learning modelling panels after applying the ordinary-OCR, realised-outcome, and macro-complete filters. {The lower panel counts projection steps. Blue rings give the source-complete count and filled blue markers give the count used for modelling.} Early open OCR cells reflect the study's restriction to OCR-specific projection paths; older 90-day bank bill {paths were excluded from the OCR sample}.}
    \label{fig:taylor_panel_input_presence}
\end{figure}

\begin{table}[t]

\centering
\caption{{Inclusion of individual Monetary Policy Statement releases, November 2016 to February 2026.}}
\label{tab:release_inventory}
\begin{tabular}{lcccc}
\toprule
Year & February & May & August & November \\
\midrule
2016 & --- & --- & --- & O 0/0 \\
2017 & O 0/0 & O 0/0 & O 13/0 & O 0/0 \\
2018 & O 13/0 & O 13/0 & O 13/0 & O 13/0 \\
2019 & O 13/0 & O 13/0 & O 13/0 & O 13/3 \\
2020 & O 13/3 & \textbf{R} 13/0 & \textbf{R} 13/0 & \textbf{U} 13/0 \\
2021 & \textbf{U} 9/0 & O 13/3 & O 13/3 & O 13/3 \\
2022 & O 13/3 & O 13/3 & O 13/3 & O 13/3 \\
2023 & O 13/3 & O 13/3 & O 13/3 & O 13/3 \\
2024 & O 13/3 & O 13/3 & O 13/3 & O 13/3 \\
2025 & O 13/2 & O 13/1 & O 13/0 & O 13/0 \\
2026 & O 13/0 & --- & --- & --- \\
\bottomrule
\end{tabular}\par\smallskip
\begin{minipage}{0.96\linewidth}
\footnotesize {Each entry gives the path classification followed by the number of projection steps with complete source inputs (out of 13) and the number of medium-term forecasts scored in the mandate-specific evaluation (out of three). O denotes an ordinary OCR path. R denotes an OCR-labelled path whose comparability at the effective lower bound could not be established. U denotes a path identified as unconstrained by its series label (November 2020) or identifier (February 2021). A zero evaluation count can also reflect insufficient training history or target quarters beyond the outcome window. Dashes fall outside the study period.}
\end{minipage}
\end{table}

\begin{figure}[b]
    \centering
    \includegraphics[width=\linewidth]{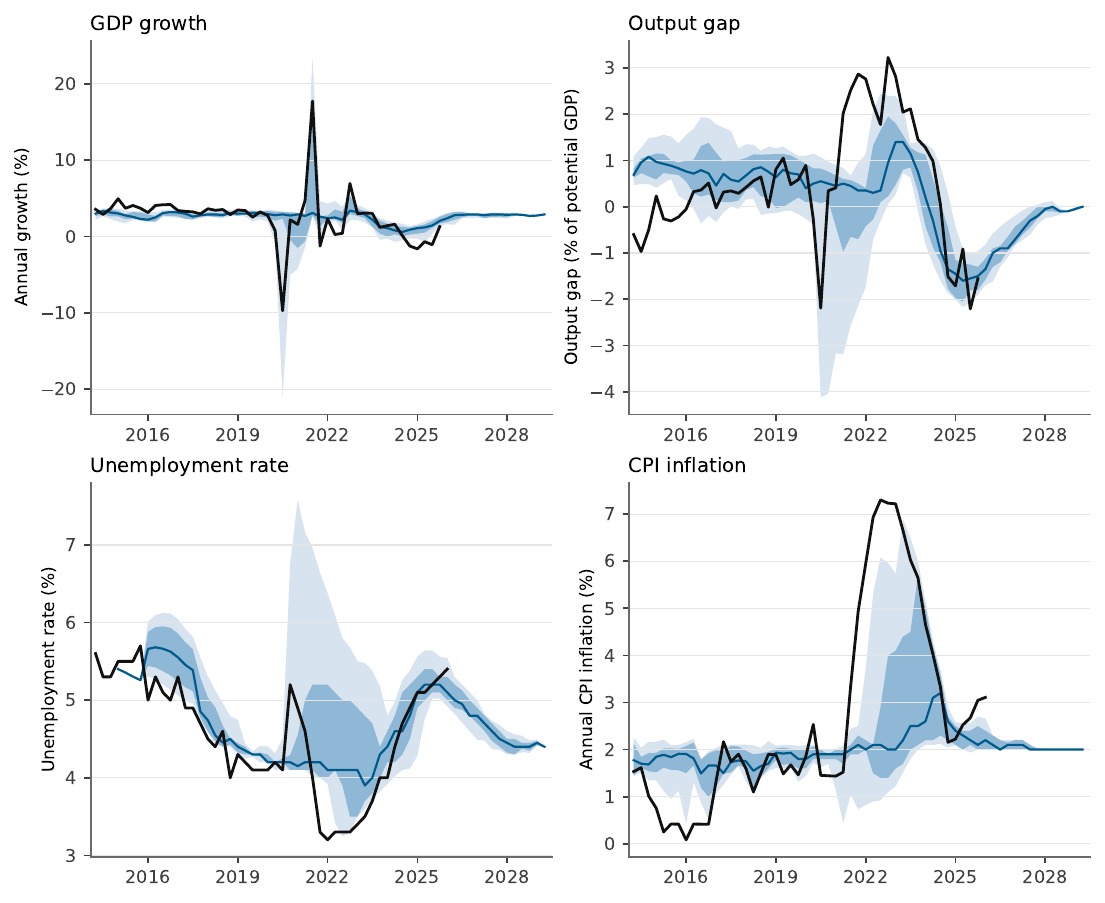}
    \caption{RBNZ macroeconomic projections across vintages. The panels show GDP growth, output gap, unemployment, and CPI inflation alongside realised values or later estimates for the same quarters. The 25--75\% and 10--90\% bands describe the cross-vintage distribution of published paths at each target quarter. CPI inflation, the output gap, and {unemployment entered the models. GDP growth is shown for comparison.}}
    \label{fig:appendix_macro_projection_inputs}
\end{figure}

{Figure~\ref{fig:appendix_macro_projection_inputs} {compares each release's macroeconomic projections with realised values or later estimates for the same quarters.} The inflation, output-gap and unemployment {projections also provided} the inputs for the Taylor signals illustrated below.}

\begin{figure}[htbp]
    \centering
    \includegraphics[width=\linewidth]{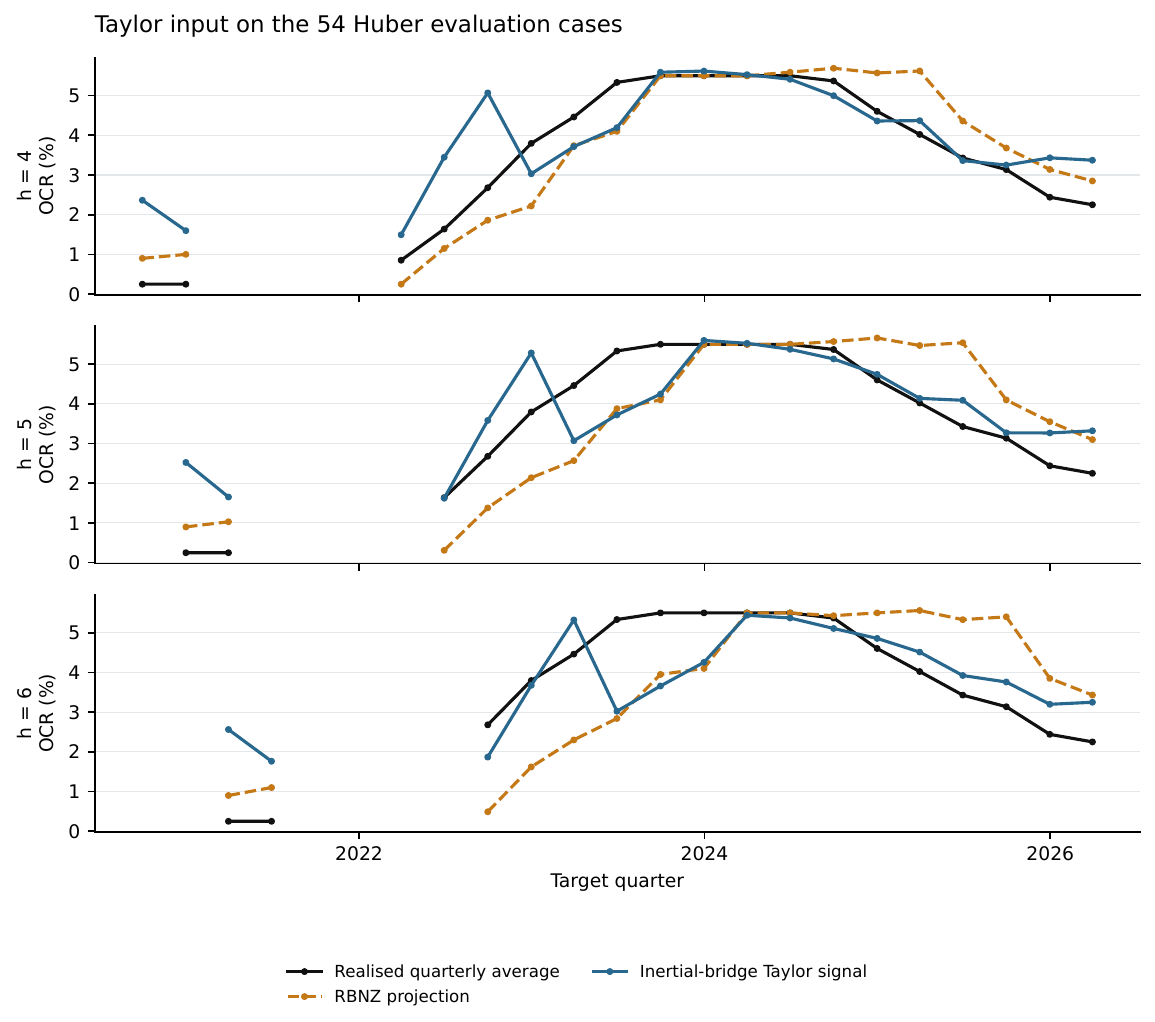}
    \caption{Inertial-bridge Taylor input on {{the mandate-specific model's evaluation sample}}, with 19, 18, and 17 cases at \(h=4,5,6\), respectively. RBNZ projections and daily weighted quarterly-average realised OCR are shown on the same cases. {Gaps indicate missing or excluded cases.}}
    \label{fig:appendix_realtime_taylor_ml_signal}
\end{figure}

Figure~\ref{fig:appendix_realtime_taylor_ml_signal} shows the inertial-bridge input on the 54 forecasts used to evaluate the mandate-specific correction. We calibrated the signal using earlier observable outcomes and matched it by release, target quarter and horizon. The model also used the hard-switch and linear-bridge signals.

\FloatBarrier
\section{Appendix. Robustness of the New Zealand corrections}
\label{sec:appendix_ml_robustness}

{Table~\ref{tab:appendix_ml_corrected_full} shows how the measured gain changes with the outcome definition and the inclusion of particular releases or target periods. Excluding target quarters from 2020Q2 through 2021Q4 removed six of the 54 forecasts.}

\begin{table}[H]
\centering
\caption{Sensitivity checks for {{the medium-horizon mandate-specific correction}}.}
\label{tab:appendix_ml_corrected_full}
\begin{tabular}{lrrr}
\toprule
Check & $N$ & RBNZ MAE & MAE gain (pp) \\
\midrule
Full pooled sample & 54 & 0.991 & 0.395 \\
COVID targets excluded & 48 & 1.024 & 0.392 \\
Quarter-end OCR target & 54 & -- & 0.416 \\
Leave-one-vintage-out range & -- & -- & 0.364--0.477 \\
\bottomrule
\end{tabular}
\begin{minipage}{0.96\textwidth}
\footnotesize Notes. The gain for the mandate-specific correction is RBNZ absolute error minus calibrated absolute error. {The quarter-end row measures gain against quarter-end outcomes. The leave-one-vintage-out row gives the range of gains after omitting each release's forecasts in turn without refitting the model.}
\end{minipage}
\end{table}

{The cap bound in 11 of 54 forecasts (20.4\%). Of those 11, eight improved on the published path and three increased absolute error.} {Across all 54 forecasts, the correction reduced MAE in each of the projected easing, flat and tightening groups.}

Table~\ref{tab:full_candidates} {gives the accuracy of all ten candidates on the common sample used for selection-adjusted inference.}

\begin{table}[H]

\centering
\caption{{Specifications and accuracy of the ten candidate adjustments on their common evaluation sample.}}
\label{tab:full_candidates}
\small
\setlength{\tabcolsep}{3pt}
\begin{tabular}{llrrrrrrr}
\toprule
Candidate & Settings$^{a}$ & Mult. & Cap & Min. & MAE & RMSE & Bias & Wins (\%) \\
\midrule
Published OCR & --- & --- & --- & --- & 1.019 & 1.249 & -0.060 & --- \\
Mean bias, pooled & --- & 0.5 & --- & 12 & 1.160 & 1.399 & -0.150 & 4.1 \\
Mean bias, separate & --- & 0.5 & --- & 6 & 1.160 & 1.412 & -0.152 & 8.2 \\
Ridge, core & 10 & 0.5 & --- & 12 & 0.848 & 1.055 & -0.478 & 63.3 \\
Ridge, all & 10 & 0.5 & --- & 12 & 0.802 & 1.001 & -0.448 & 67.3 \\
Ridge, all & 30 & 0.75 & 1 & 12 & 0.932 & 1.148 & -0.662 & 49.0 \\
Ridge, separate & 10 & 0.5 & 1 & 6 & 0.816 & 0.989 & -0.358 & 69.4 \\
Elastic Net & 0.1, 0.2 & 0.5 & 1 & 12 & 0.809 & 1.056 & -0.426 & 59.2 \\
\textbf{Huber} & 0.1, 1.5 & 0.5 & 1 & 12 & 0.623 & 0.773 & -0.006 & 77.6 \\
Boosting & Stumps$^{b}$ & 0.5 & 1 & 12 & 1.099 & 1.341 & -0.233 & 44.9 \\
Ridge--Huber agreement & Gate$^{c}$ & 0.5 & 1 & 12 & 0.631 & 0.852 & -0.231 & 67.3 \\
\bottomrule
\end{tabular}\par\smallskip
\begin{minipage}{0.98\linewidth}
\footnotesize {All rows refer to the same 49 forecasts from 18 releases. {Models pooled horizons unless marked separate.} Core {predictors comprised} the release-date OCR, the published rate and macroeconomic projections, the projected change in OCR and horizon indicators. Ridge specifications labelled all or separate, Elastic Net, Huber, boosting and the agreement rule {also used the Taylor}-derived predictors. The {multiplier scaled} the estimated correction before capping. A dash in the cap column denotes an uncapped forecast. Min.\ is the minimum number of eligible training observations. Bias is forecast minus realised OCR. Wins are the percentage of cases with smaller absolute error than the published path. \({}^{a}\)Settings give the Ridge penalty, the Elastic Net penalty and L1 ratio, or the Huber penalty and robustness threshold, respectively. \({}^{b}\){The pooled boosting candidate used 30 depth-one trees, a learning rate of 0.03 and at least three observations per leaf. The supplementary horizon-specific model used 40 depth-one trees, a learning rate of 0.05 and at least two observations per leaf.} \({}^{c}\)The agreement {rule averaged} the Ridge and Huber corrections when their {signs agreed and otherwise applied} zero correction. The Ridge {penalty was 10 and the Huber settings were} 0.1 and 1.5.}
\end{minipage}
\end{table}
\FloatBarrier
\subsection{Inference across candidates and forecast origins}
{We used a block bootstrap to estimate how large the best observed gain among the ten candidates could be if none improved on the published path on average.} Let $d_{v,h,k}$ be the RBNZ absolute error minus the absolute error of candidate $k$ on the 49 cases common to all ten challengers and the benchmark. {We centred each candidate's paired absolute-error gains by their mean over the common cases}, $d^c_{v,h,k}=d_{v,h,k}-\bar d_k$. For each of 10,000 draws, we sampled circular blocks of $L$ consecutive eligible vintage clusters, concatenated them and truncated to 18 clusters. {Each resampled cluster retained all ten candidates' centred gains at every available horizon.} We divided each resampled sum by its resampled case count to preserve the row-weighted estimand. The statistic is $M^*=\max_k\bar d^{c,*}_k$; subtracting its 95th percentile from each observed $\bar d_k$ yields an approximate simultaneous one-sided lower bound. The global $p$-value is $(1+\#\{M^*\geq\max_k\bar d_k\})/(10000+1)$. The random seed was 20261022.

\begin{table}[!htbp]
\centering
\caption{{Selection-adjusted gain for the mandate-specific correction under alternative vintage-block lengths.}}
\label{tab:selection_block_sensitivity}
\begin{tabular}{rrrr}
\toprule
Block length & Mean gain & Simultaneous lower bound & Global $p$ \\
\midrule
1 & 0.396 & 0.126 & 0.006 \\
2 & 0.396 & 0.040 & 0.031 \\
\textbf{3}$^{\dagger}$ & 0.396 & \textbf{-0.011} & \textbf{0.055} \\
4 & 0.396 & -0.033 & 0.066 \\
5 & 0.396 & -0.052 & 0.072 \\
6 & 0.396 & -0.069 & 0.080 \\
\bottomrule
\end{tabular}
\begin{minipage}{0.96\textwidth}
\footnotesize Notes. All rows use the same 49 cases, 18 eligible origins and ten challengers. Gains and lower bounds are in percentage points. $\dagger$ {marks the prespecified reference block length of three eligible releases.} Length one is an independent-origin diagnostic. The global test asks whether any of the ten candidates improves expected accuracy. Bounds are approximate simultaneous one-sided 95\% bounds.
\end{minipage}
\end{table}

{We measured block length in consecutive eligible origins. Exclusions created gaps in the calendar sequence.} Circular wrapping gives each origin equal marginal sampling probability but introduces an artificial end-to-start boundary. {We resampled the differences in forecast loss without refitting the models} {and assumed sufficient stability and weak dependence of the loss process.} It is an unstudentized maximum-gain sensitivity analysis, not Hansen's studentized superior-predictive-ability test \parencite{Hansen2005SPA}. In particular, standard stationary-loss arguments do not directly establish validity for this small, recursively estimated, unbalanced panel. {The block-length sensitivity remains material for this New Zealand model-selection comparison.}

\section{Appendix. Taylor Calibration and Real-Time Sensitivity}
\label{sec:appendix_taylor_details}

\subsection{Taylor-rule specifications}

\subsubsection{Canonical Taylor Rule Specification}
\label{sec:canonical_taylor}

To establish a transparent empirical benchmark, we mapped the RBNZ's {ex ante} macroeconomic projections into an implied policy-rate path using a forward-looking Taylor rule. For each MPS vintage $v$ and forecast horizon $h$, let $\pi_{v,h}$ denote the projected annual CPI inflation, and let $\hat{y}_{v,h}$ denote the projected output gap. The \emph{unsmoothed canonical Taylor rule} is defined by
\begin{equation}\label{eq:canonical_taylor}
    i^{\text{CT}}_{v,h} \;=\; r^{*} \;+\; \pi_{v,h} \;+\; \lambda_{\pi}\bigl(\pi_{v,h} - \pi^{*}\bigr) \;+\; \lambda_{y}\,\hat{y}_{v,h},
\end{equation}
where $r^{*}$ denotes the neutral real rate, fixed at 1.0\% as a calibration assumption, and $\pi^{*}=2.0\%$ is the midpoint of the RBNZ's inflation target band. The response weights satisfy $\lambda_{\pi},\lambda_y\geq0$. The standard Taylor (1993) calibration sets both weights to 0.50 and satisfies the Taylor principle, $1+\lambda_\pi>1$.

\subsubsection{Dual-Mandate Augmentation}
\label{sec:dual_mandate}

The March 2018 Policy Targets Agreement added maximum sustainable employment alongside price stability, and May 2018 was the first MPS vintage in our dual-mandate sample \parencite{RBNZ2018PTA}. To represent this regime, we augmented Equation~\eqref{eq:canonical_taylor} with an unemployment-gap term. Let $u_{v,h}$ denote the RBNZ's projected unemployment rate, and let $u^{*}$ denote a sustainable-unemployment calibration benchmark. The \emph{unsmoothed dual-mandate Taylor rule} was
\begin{equation}\label{eq:dual_mandate}
    i^{\text{DM}}_{v,h} \;=\; i^{\text{CT}}_{v,h} \;-\; \phi_{u}\bigl(u_{v,h} - u^{*}\bigr),
\end{equation}
where $\phi_{u}\geq 0$ is the unemployment-gap response weight in the main validation grid. When projected unemployment exceeds $u^{*}$, a positive $\phi_u$ lowers the rule-implied policy rate relative to the canonical rule. {The grid used to construct real-time {predictors allowed either sign} (Section~\ref{sec:taylor_transfer}).}

\subsubsection{Policy Rate Smoothing and Taylor-rule Grid Search Calibration}
\label{sec:smoothing_calibration}

{To allow for gradual adjustment in policy rates} \parencite{ClaridaGaliGertler2000, Woodford2001}, {we smoothed successive rule-implied rates within each vintage.} Let $i^{*}_{v,h}$ denote the unsmoothed prescription (either $i^{\text{CT}}_{v,h}$ or $i^{\text{DM}}_{v,h}$), and let $\tilde{i}_{v,0}$ denote the observed OCR prevailing at the MPS release date. The \emph{smoothed} policy path was
\begin{equation}\label{eq:smoothing}
    \tilde{i}_{v,h} \;=\; \rho\,\tilde{i}_{v,h-1} \;+\; (1-\rho)\,i^{*}_{v,h}, \qquad h = 1, 2, \ldots, H,
\end{equation}
where $\rho \in [0,1]$ is the smoothing parameter.

{A discrete grid search selected the parameter vector} $\boldsymbol{\theta}^* = (\lambda_{\pi}, \lambda_{y}, u^{*}, \phi_{u}, \rho)$. The validation grid and selected medium-horizon values appear in Section~\ref{sec:taylor_transfer}. The objective minimised MAE against realised OCR over the dual-mandate-era evaluation sample (May~2018 to December~2023), so these Taylor comparisons are {ex post} diagnostic benchmarks rather than pseudo-out-of-sample forecasts.

We distinguished three calibration designs. \emph{Horizon-specific tuning} selected a separate vector for each projection step and provided the {ex post} validation frontier reported in Table~\ref{tab:medium_horizon_taylor_comparison}. \emph{Pooled $h=4$--$6$ tuning} selected one vector across the medium-horizon window. \emph{Short-calibrated $h=1$--$3$ tuning} selected one vector from short-horizon errors and transferred it to later horizons. Section~\ref{sec:taylor_transfer} reports the pooled and transfer checks. Table~\ref{tab:design_taxonomy} separates these validation exercises from the expanding-window forecasts.

\begin{figure}
    \centering
    \includegraphics[width=0.8\linewidth]{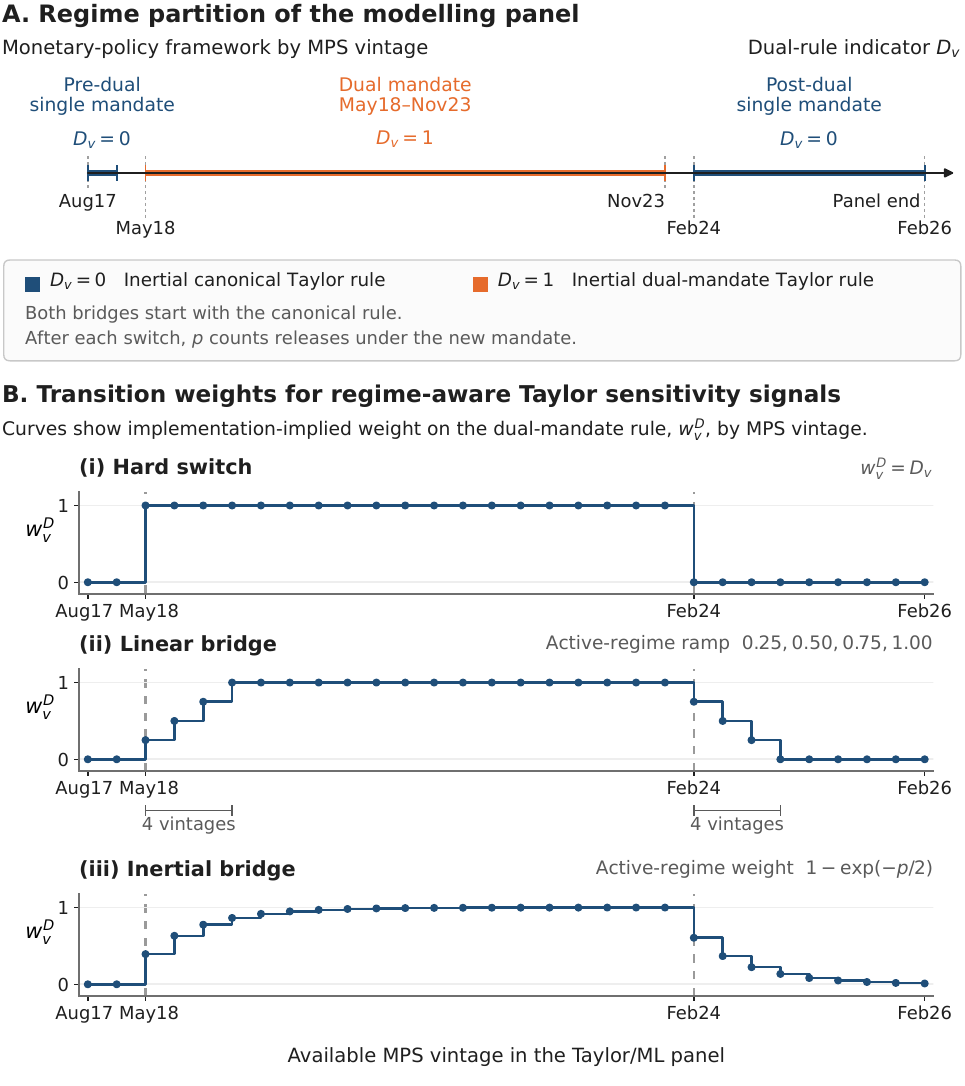}
    \caption{{Dual-mandate weights across Monetary Policy Statement releases. All three {specifications used} the canonical Taylor rule through February 2018. {In August 2017 and February 2018, both rules used the same initial parameters, including a zero unemployment weight. {The two rule paths therefore coincided at both releases.}} The hard {switch moved} entirely to the dual-mandate rule in May 2018 and back to the canonical rule in February 2024. At each change, the linear {bridge gave} the incoming rule one-quarter more weight per release {until it reached} full weight at the fourth release. The inertial {bridge approached} full weight gradually.}}
    \label{fig:bridges}
\end{figure}

\subsection{Taylor-rule benchmarking and dual-mandate-era results}
\label{sec:taylor_results}

Table~\ref{tab:medium_horizon_taylor_comparison} compares {ex post} horizon-specific Taylor benchmarks over May 2018--December 2023 on 19 matched forecasts per horizon. The benchmarks used same-vintage inputs but parameters selected on the evaluation sample.

\begin{table}[!ht]
\fontsize{9pt}{10pt}\selectfont
\centering
\caption{Horizon-specific Taylor validation accuracy, dual-mandate era.}
\label{tab:medium_horizon_taylor_comparison}
\begin{tabular}{llrrrr}
\toprule
$h$ & Forecast & $N$ & MAE & RMSE & Bias \\
\midrule
4 & RBNZ projection & 19 & 0.528 & 0.673 & -0.045 \\
  & Canonical Taylor & 19 & 2.099 & 2.347 & 1.871 \\
  & Tuned inertial modified Taylor & 19 & 0.659 & 0.803 & 0.496 \\
\midrule
5 & RBNZ projection & 19 & 0.839 & 1.012 & -0.111 \\
  & Canonical Taylor & 19 & 1.581 & 1.749 & 1.105 \\
  & Tuned inertial modified Taylor & 19 & 0.741 & 0.915 & 0.344 \\
\midrule
6 & RBNZ projection & 19 & 1.135 & 1.355 & -0.125 \\
  & Canonical Taylor & 19 & 1.520 & 1.778 & 0.648 \\
  & Tuned inertial modified Taylor & 19 & 0.869 & 1.068 & 0.551 \\
\bottomrule
\end{tabular}
\begin{minipage}{0.94\linewidth}
\footnotesize Notes. Errors are in OCR percentage points against the daily weighted quarterly-average realised target. Bias is forecast minus realised OCR. {For the tuned inertial row, we selected parameters separately by horizon using the full dual-mandate evaluation sample. The row therefore gives an} {ex post} validation frontier.
\end{minipage}
\end{table}

\begin{figure}[!htbp]
\centering
\includegraphics[width=0.88\linewidth]{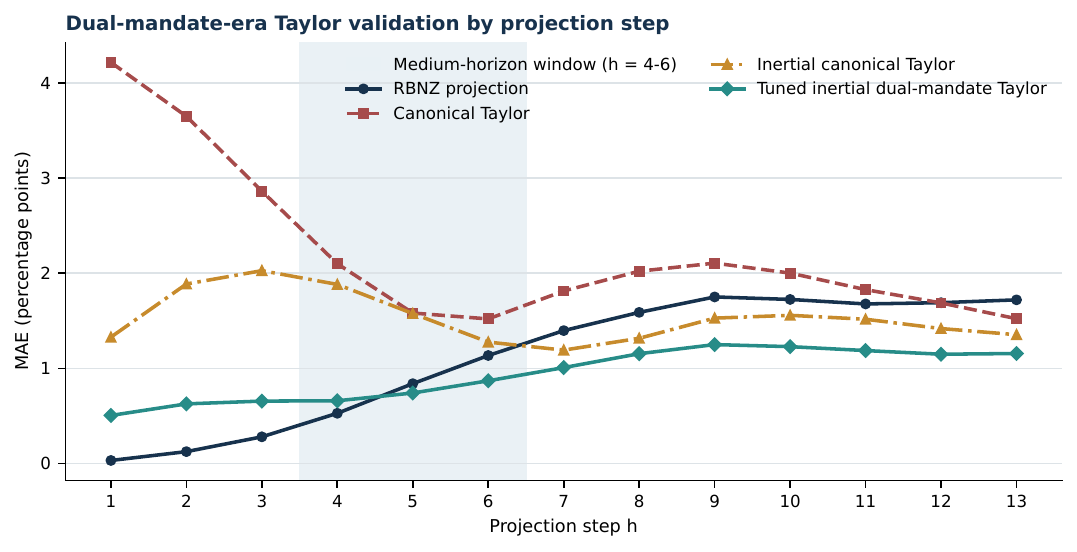}
\caption{MAE by projection horizon for the RBNZ projection and Taylor-rule validation benchmarks. {For the tuned inertial curve, we selected parameters separately by horizon. The shaded band marks} \(h=4\)--\(6\).}
\label{fig:taylor_corrected_mae}
\end{figure}

Figure~\ref{fig:taylor_corrected_mae} {compares the RBNZ path and the Taylor benchmarks across the full range of horizons.} Canonical Taylor MAEs were 2.099, 1.581 and 1.520 at $h=4,5,6$. The horizon-tuned inertial rule was more accurate but still trailed the RBNZ at $h=4$ (0.659 versus 0.528). It had lower MAE at $h=5$ (0.741 versus 0.839) and $h=6$ (0.869 versus 1.135), with positive bias throughout. Section~\ref{sec:taylor_transfer} gives the pooled and short-calibrated comparisons.

\subsection{Sensitivity to Taylor calibration and vintage information}\label{sec:taylor_transfer}

The {ex post} validation grid fixed \(r^*=1.0\) and \(\pi^*=2.0\), and searched \(\lambda_\pi,\lambda_y\in\{0,0.5,1.0\}\), \(u^*\in\{4.0,4.5,5.0\}\), \(\phi_u\in\{0,0.5,1.0,1.5\}\), and \(\rho\in\{0,0.5,0.7,0.85\}\). The horizon-specific inertial selections at \(h=4\) and \(h=5\) used \((\lambda_\pi,\lambda_y,u^*,\phi_u,\rho)=(0,0,4.0,1.5,0.85)\); at \(h=6\), the selected vector was \((0.5,0,4.0,1.5,0.85)\). The pooled \(h=4\)--\(6\) {vector was} \((0,0,4.0,1.5,0.85)\).

On the three medium horizons, the fixed pooled vector gave MAE of 0.659, 0.741, and 1.036 at \(h=4,5,6\), compared with 0.528, 0.839, and 1.135 for the RBNZ path. A vector selected only on \(h=1\)--\(3\), \((0,0,4.0,0,0.85)\), gave MAE of 0.737, 0.855, and 1.154 at the three medium horizons. The pooled validation rule therefore recorded lower MAE at \(h=5\) and \(h=6\), whereas the short-calibrated transfer did not beat the RBNZ path at any medium horizon.

The real-time feature generator used a separate compact grid, \(\lambda_\pi,\lambda_y\in\{0,0.5,1.0\}\), \(u^*\in\{4.5,5.5\}\), \(\phi_u\in\{-0.5,0,0.5\}\), and \(\rho\in\{0.5,0.7,0.85\}\), with \(r^*=1.0\) and \(\pi^*=2.0\). Before 18 eligible calibration rows were available, it carried forward the last available parameters, beginning from the conventional fallback \((0.5,0.5,4.5,0,0.7)\). Sixteen of the 30 vintages used tuned parameters and 14 used the fallback or carried-forward vector.{ Among the 19 releases used to evaluate the Huber forecasts, 13 used tuned parameters and six used the fallback. The active rule used \(\phi_u=-0.5\) at 12 releases in the dual-mandate period and zero at the remaining dual-mandate release and the six other evaluation releases.}

\begin{figure}[htbp]
\centering
\includegraphics[width=0.96\linewidth]{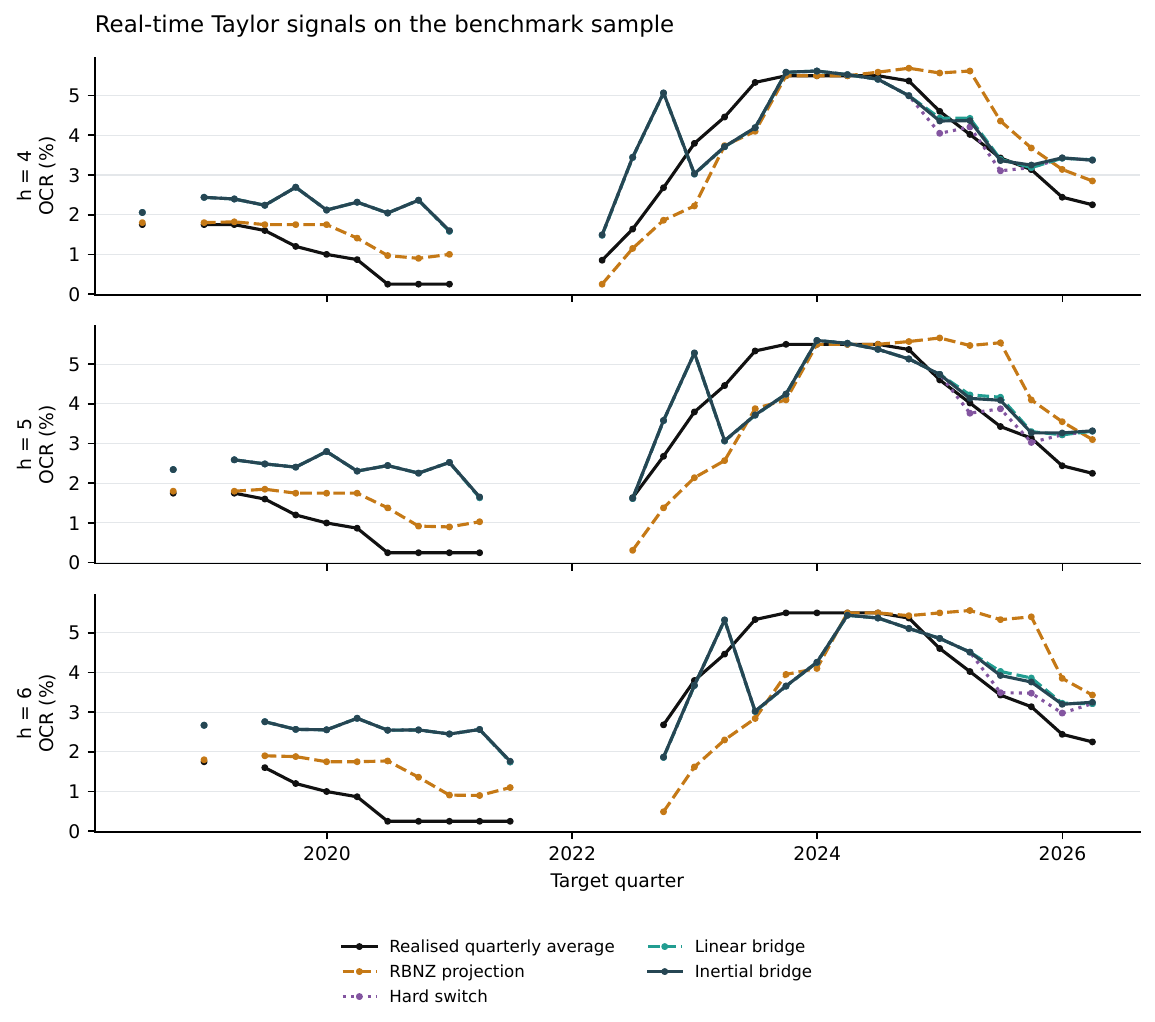}
\caption{Real-time regime-aware Taylor signals, ordinary RBNZ projections, and daily weighted quarterly-average realised OCR on the benchmark sample in Table~\ref{tab:appendix_realtime_taylor}, with 27, 26, and 25 cases at \(h=4,5,6\), respectively. This sample is broader than {the mandate-specific model's evaluation sample} in Figure~\ref{fig:appendix_realtime_taylor_ml_signal}. Gaps indicate missing or excluded cases.}
\label{fig:appendix_realtime_taylor_paths}
\end{figure}

Table~\ref{tab:appendix_realtime_taylor} {summarises the errors for each real-time Taylor rule.} Figure~\ref{fig:appendix_realtime_taylor_paths} {shows how the three rule-implied paths compare with the published and realised OCR at each horizon.} We calibrated each signal recursively using information available before the held-out vintage. None dominated the RBNZ path at \(h=4\) or \(h=5\). The hard-switch signal was marginally better at \(h=6\), with MAE of 1.115 compared with 1.147. These signals entered the mandate-specific correction as predictors.

\begin{table}[!htbp]
\fontsize{9pt}{10pt}\selectfont

\centering
\caption{Real-time regime-aware Taylor benchmarks at medium horizons.}
\label{tab:appendix_realtime_taylor}
\begin{tabular}{llrrrr}
\toprule
$h$ & Forecast & $N$ & MAE & RMSE & Bias \\
\midrule
4 & RBNZ projection & 27 & 0.573 & 0.723 & 0.170 \\
  & Hard-switch Taylor & 27 & 0.851 & 1.073 & 0.554 \\
  & Linear-bridge Taylor & 27 & 0.834 & 1.068 & 0.587 \\
  & Inertial-bridge Taylor & 27 & 0.839 & 1.070 & 0.586 \\
\midrule
5 & RBNZ projection & 26 & 0.866 & 1.054 & 0.172 \\
  & Hard-switch Taylor & 26 & 0.945 & 1.173 & 0.559 \\
  & Linear-bridge Taylor & 26 & 0.957 & 1.179 & 0.598 \\
  & Inertial-bridge Taylor & 26 & 0.952 & 1.179 & 0.595 \\
\midrule
6 & RBNZ projection & 25 & 1.147 & 1.372 & 0.189 \\
  & Hard-switch Taylor & 25 & 1.115 & 1.369 & 0.571 \\
  & Linear-bridge Taylor & 25 & 1.162 & 1.384 & 0.617 \\
  & Inertial-bridge Taylor & 25 & 1.154 & 1.381 & 0.612 \\
\bottomrule
\end{tabular}
\\
\begin{minipage}{0.96\textwidth}
\footnotesize Notes. Each Taylor signal was generated under an expanding-window real-time protocol. Errors and bias are in OCR percentage points.
\end{minipage}
\end{table}

{\clearpage
\section{Appendix. Nordic forecast evaluation}\label{app:nordic-validation}
\paragraph{Vintages and coverage.}
{The origin rate was the effective policy rate on the release date. To calculate the realised quarterly average, we used the rate in force on each calendar day, carrying the prevailing rate forward over weekends and holidays.} {For Sweden, we averaged the three monthly year-on-year inflation rates for each quarter within each vintage. We used CPI} before the September 2017 target-index change and CPIF thereafter \parencite{sweTarget2017}. We used the Swedish GDP gap and survey unemployment. For Norway we used headline CPI, the mainland output gap and registered unemployment. {Headline CPI measures the inflation rate Norges Bank targets.} The Norwegian inflation target changed from 2.5\% to 2\% in March 2018 \parencite[section~5.5]{norTarget2018}.

Each case required a continuous path of predictors from the release quarter to the target. Of 306 mature Swedish medium-horizon cases, 306 had complete predictors and 273 could be scored after the training minimum. The corresponding Norwegian counts were 198, 128 and 102. {The 70 incomplete Norwegian cases came from 25 releases between October 2008 and December 2020. All had incomplete paths for registered unemployment. This was the only missing input in 67 cases. The other three also lacked complete paths for inflation and the output gap. The scored Swedish releases ran from 21 April 2009 to 18 December 2025, and the Norwegian releases from 16 March 2017 to 18 December 2025. Norway's 35 releases fell in 34 calendar quarters because the bank issued a monetary policy update on 7 May and its quarterly report on 18 June 2020.} Multiple releases and targets make case counts larger than the number of independent policy episodes.

\paragraph{Estimation and uncertainty.}
Starting from the rate in force, the common rule smoothed $1+\pi+a(\pi-\pi^*)+c g$, where $\pi$ is projected inflation, $\pi^*$ the inflation target and $g$ the output gap. The previous rate received weight $\rho$. For each release we selected $a,c\in\{0,0.5,1\}$ and $\rho\in\{0.5,0.7,0.85\}$ by MAE on completed release-quarter and next-two-quarter forecasts. We used $(0.5,0.5,0.7)$ until 18 eligible rows were available. Each vintage retained the signal available when it was published. Scaling and median preprocessing used training data alone. Huber regression used $\epsilon=1.5$, penalty 0.1 and at most 1,000 iterations. For Norway and Sweden, training targets had to end strictly before the publication date. The matched New Zealand evaluation retained the original release-month convention.

At the first shared evaluation quarter (2019 Q4), New Zealand had 12 eligible training cases from five releases, Sweden had 204 from 70 and Norway had 47 from 20.

The primary intervals used 10,000 circular draws of four consecutive calendar quarters per block, retaining gaps, all forecasts from each sampled quarter and their case weights. We formed a 97.5\% percentile interval for each country to give approximate 95\% simultaneous coverage for the two comparisons. {These intervals were conditional on the fitted forecasts.}

{When each scored release quarter received equal weight, the portable correction increased MAE relative to the published path by 13.9 bp in Sweden and 22.9 bp in Norway. Using the Norwegian rate announced at the meeting in place of the effective rate increased the correction's MAE relative to the bank's by 27.2 bp on the same 102 cases.} {On the same 102 forecasts, the portable model's MAE exceeded the bank's by 23.2 bp using headline CPI and by 25.0 bp using} \href{https://www.norges-bank.no/en/topics/Monetary-policy/Inflation/}{{CPI-ATE}}{, the bank's main indicator of underlying inflation.}

Restricting all three countries to outcomes through March 2026 gave portable gains of $+22.6$, $-15.2$ and $-24.0$ bp in New Zealand, Sweden and Norway, respectively. At fixed neutral real rates of 0\% and 2\%, the corresponding gains were $+11.5$ and $+26.4$ bp in New Zealand, $-17.3$ and $-18.1$ bp in Sweden, and $-27.2$ and $-22.1$ bp in Norway.

\paragraph{Cross-checks against published benchmarks.}
For the Swedish comparison we applied the outcome cutoff in \textcite{nordstrom2020} to the Riksbank's historical rate series, including releases before the correction could be trained. The forecast counts and the ordering of the two benchmarks agree at all three horizons (Table~\ref{tab:nordic-literature}). Small differences in RMSE mean we could not establish whether the two calculations used precisely the same observations. Nordstr{\"o}m also compared market-implied rates. {Our numerical check covered} the published path and the unchanged rate.

\begin{table}[htbp]\centering
\caption{Swedish benchmark RMSE through March 2019, in percentage points.}\label{tab:nordic-literature}
\small
\begin{tabular}{@{}lrrrrr@{}}
\toprule
 & & \multicolumn{2}{c}{Riksbank} & \multicolumn{2}{c}{Unchanged rate} \\
\cmidrule(lr){3-4}\cmidrule(l){5-6}
Months & Forecasts & Published & Reconstructed & Published & Reconstructed \\
\midrule
3 & 70 & 0.29 & 0.33 & 0.52 & 0.54 \\
12 & 65 & 1.16 & 1.18 & 1.27 & 1.30 \\
24 & 59 & 2.02 & 2.03 & 1.64 & 1.64 \\
\bottomrule
\end{tabular}

\par\smallskip\begin{minipage}{.96\linewidth}\footnotesize The published columns give the RMSE values reported by Nordstr{\"o}m. We reconstructed the comparison from Riksbank releases, using the effective rate at each release as the unchanged-rate forecast. The external model {evaluation used MAE} in basis points.\end{minipage}
\end{table}

In our scored samples, both banks also had lower MAE than an unchanged rate at three, six and nine months (Table~\ref{tab:nordic-horizons}), matching the direction in \textcite[Tables~2--3]{kool2012utrecht}. Their benchmark used the last five market days of the preceding month. At two years their Swedish MAE difference favoured the bank by 3.1 bp and was statistically uncertain. On our eligible Swedish cases the unchanged rate had lower MAE by 33.0 bp. Differences in sample, release coverage and benchmark timing limit comparisons of the size of these gaps.

\subsection{Forecast accuracy from the release quarter to three years ahead}\label{sec:nordic-horizons}
To examine where {the medium-horizon ranking changed}, we extended the portable model to thirteen quarter offsets, including the partly observed release quarter. The unchanged-rate {benchmark held} the release-day rate fixed (the Flat column in the table). Training pooled offsets 0--2, 3--5, 6--8 and 9--11, with a final window of offsets 10--12 supplying the 36-month estimate. The rule calibration and adjustment limits followed the primary design. Figure~\ref{fig:nordic-horizons} in Results shows the resulting gains. {For New Zealand, training {eligibility followed} the release-month convention, with outcomes through March 2026.} {For the Nordic forecasts we used actual publication dates} and outcomes through September 2026.

\begin{table}[htbp]\centering
\caption{Mean absolute errors and gains at each Nordic horizon, in basis points.}\label{tab:nordic-horizons}
\small\setlength{\tabcolsep}{3pt}
\begin{tabular}{@{}lrrrrrrrrrr@{}}
\toprule
 & \multicolumn{5}{c}{Sweden} & \multicolumn{5}{c}{Norway} \\ \cmidrule(lr){2-6}\cmidrule(lr){7-11} Months & $n$ & Bank & Model & Flat & Gain & $n$ & Bank & Model & Flat & Gain \\
\midrule
Release quarter & 100 & 0.7 & 5.5 & 7.0 & -4.8 & 54 & 0.5 & 2.2 & 3.1 & -1.6 \\
3 & 99 & 10.6 & 13.3 & 26.1 & -2.7 & 53 & 4.7 & 5.9 & 18.1 & -1.2 \\
6 & 98 & 26.2 & 29.0 & 47.6 & -2.8 & 49 & 14.3 & 15.0 & 33.7 & -0.7 \\
\textbf{9} & 92 & 28.5 & 51.6 & 49.3 & -23.0 & 35 & 28.6 & 55.5 & 58.6 & -26.9 \\
\textbf{12} & 91 & 44.8 & 59.4 & 63.2 & -14.6 & 34 & 43.5 & 68.5 & 77.2 & -25.0 \\
\textbf{15} & 90 & 65.5 & 72.0 & 77.1 & -6.4 & 33 & 61.7 & 79.3 & 96.1 & -17.6 \\
18 & 84 & 90.4 & 87.8 & 87.9 & +2.6 & 28 & 90.9 & 136.1 & 127.1 & -45.2 \\
21 & 83 & 114.8 & 102.7 & 97.7 & +12.2 & 27 & 112.2 & 152.0 & 142.6 & -39.8 \\
24 & 82 & 138.2 & 117.2 & 105.2 & +20.9 & 26 & 130.9 & 165.5 & 155.6 & -34.6 \\
27 & 77 & 157.6 & 117.7 & 111.9 & +39.9 & 22 & 154.9 & 196.4 & 187.9 & -41.5 \\
30 & 76 & 173.3 & 127.8 & 117.6 & +45.5 & 21 & 172.5 & 211.3 & 204.9 & -38.8 \\
33 & 74 & 187.7 & 137.0 & 122.5 & +50.7 & 20 & 178.0 & 217.7 & 212.8 & -39.6 \\
36 & 68 & 195.4 & 141.2 & 132.3 & +54.2 & 18 & 190.3 & 235.6 & 242.0 & -45.3 \\
\bottomrule
\end{tabular}

\par\smallskip\begin{minipage}{.96\linewidth}\footnotesize Bold horizon labels mark the primary nine- to fifteen-month evaluation. Model is the portable correction. Flat holds the effective release-day rate constant. Each row uses matched cases. Gain is bank MAE less model MAE before rounding. Three-year cases represent 46 Swedish and 17 Norwegian target quarters.\end{minipage}
\end{table}

The New Zealand medium-horizon points use 19, 18 and 17 forecasts, respectively. Sweden's 27--36-month gains survived four-, eight- and twelve-quarter blocks and restriction to 68 common releases. At three years an unchanged rate beat the Swedish correction (Table~\ref{tab:nordic-horizons}). Norway's six-month loss of 0.7 bp became a 0.1 bp gain on its eighteen common releases.
\clearpage
\subsection{Three-year forecasts through different policy episodes}\label{sec:nordic-episodes}
{The 68 Swedish forecasts cover thirteen target years. Two subsets illustrate how the comparisons varied across episodes.} On the 32 forecasts with targets through 2019, the Riksbank's projection was 230 bp too high on average. The correction reduced MAE by 85.3 bp, and an unchanged rate improved on the correction by a further 48.7 bp. Among fourteen forecasts targeting 2024--26, the correction improved on the bank by 16.8 bp and on the unchanged rate by 35.1 bp.

Norway's eighteen eligible three-year forecasts were issued between March 2019 and September 2023. On seven cases targeting 2022--23 the correction gained 26.4 bp. For the eleven targeting 2024--26, outcomes in the completed long-horizon training cases had averaged 44 bp below the published projections, giving each of the eleven training histories equal weight. The eventual outcomes averaged 199 bp above those eleven published paths. Lowering each path added 90.9 bp to MAE on average (Figure~\ref{fig:nordic-episodes}).

On the sixteen release quarters shared across countries, weighting quarters equally gave Sweden a gain of 19.6 bp and Norway a loss of 57.8 bp. Norges Bank's longer history of rate projections puts the tightening episode in perspective. Across eighteen three-year projections with targets ending by 2016, the bank projected rates 230 bp above the subsequent outcomes on average. {The eleven later projections fell below the realised rate on average.} These target-period groupings were examined after the outcomes became known.

\begin{figure}[htbp]\centering
\includegraphics[width=.88\linewidth,height=.245\textheight,keepaspectratio]{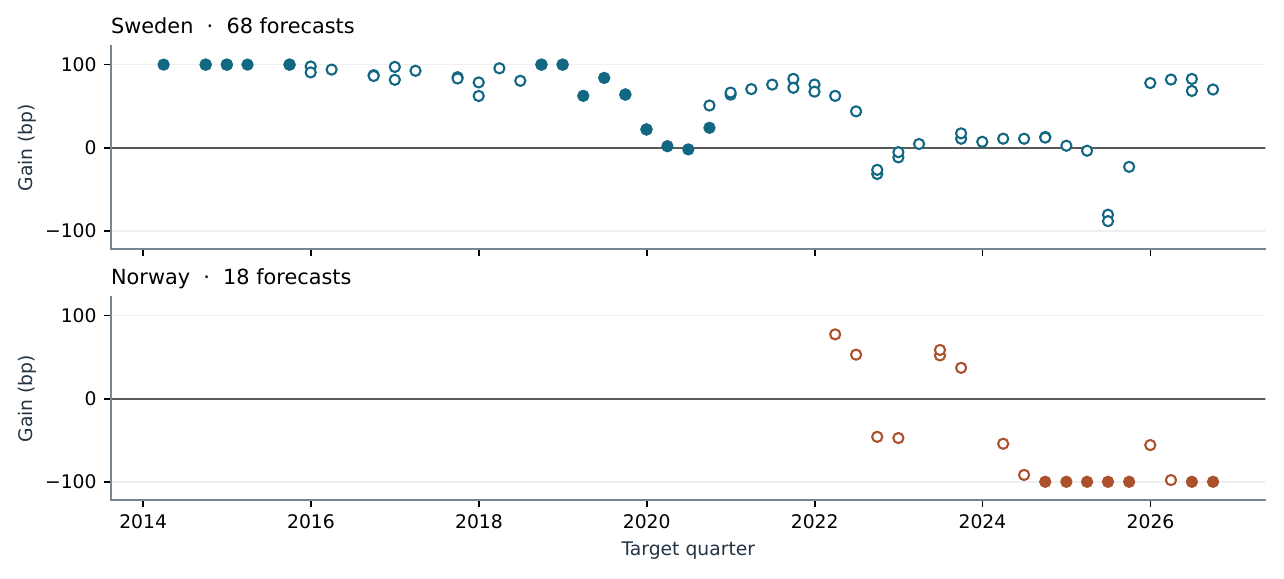}
\caption{Three-year corrections and gains by target quarter. Each point represents one release. Filled points reached the one-percentage-point adjustment limit. A negative gain means the published path was closer to the realised rate. Some releases coincide in the figure.}\label{fig:nordic-episodes}
\end{figure}}

\FloatBarrier
\section[Appendix. Paired New Zealand forecast comparisons]{Appendix. Paired New Zealand forecast comparisons}
\begin{table}[!htbp]
\centering\small
\hypertarget{nz-paired-intervals}{}
\caption[Paired MAE gains on the New Zealand forecasts]{Paired MAE gains on the 54 New Zealand forecasts, in basis points.}
\label{tab:nz-paired}
{\begin{tabular}{@{}lrrr@{}}
\toprule
Comparison & Gain & Four-quarter CI & Six-quarter CI \\
\midrule
Rate-only versus published path & 43.5 & $[8.9,71.5]$ & $[13.7,67.0]$ \\
Rate-only versus mandate-specific & 3.9 & $[-6.0,14.0]$ & $[-5.9,13.6]$ \\
Mandate-specific versus rate-plus-macro & 5.9 & $[-3.8,16.5]$ & $[-3.8,17.2]$ \\
\bottomrule
\end{tabular}}
\par\smallskip\begin{minipage}{.96\linewidth}\footnotesize
Positive gains indicate lower MAE for the first forecast in each row. The 95\% percentile intervals use 10,000 paired draws of circular blocks of calendar release quarters. We retained empty quarters and resampled all cases from each drawn quarter together, giving each forecast equal weight. These intervals condition on the fitted specifications. The separate ten-candidate selection comparison uses 49 forecasts (Table~\ref{tab:selection_block_sensitivity}). At nine, twelve and fifteen months, rate-only MAE was 36.1, 56.2 and 76.8 bp, respectively, compared with 38.9, 57.5 and 84.8 bp for the mandate-specific correction.
\end{minipage}
\end{table}
\FloatBarrier

\clearpage
\printbibliography[title={References}]

\clearpage
\renewcommand{\listfigurename}{Figure legends}
\listoffigures
\end{document}